\pdfoutput=1
\documentclass[final,5p,times,twocolumn,sort&compress,nopreprintline]{elsarticle}

\usepackage{amsmath,amssymb}
\usepackage{booktabs}
\usepackage{longtable}
\usepackage{graphicx}
\usepackage{microtype}
\usepackage{siunitx}
\usepackage{xurl}
\usepackage{hyperref}
\usepackage{algorithm}
\usepackage{algpseudocode}
\usepackage[nameinlink]{cleveref}
\crefname{figure}{Fig.}{Figs.}
\Crefname{figure}{Fig.}{Figs.}
\crefname{table}{Table}{Tables}
\Crefname{table}{Table}{Tables}
\crefname{equation}{Eq.}{Eqs.}
\Crefname{equation}{Eq.}{Eqs.}
\crefname{section}{Section}{Sections}
\Crefname{section}{Section}{Sections}
\crefname{subsection}{Section}{Sections}
\Crefname{subsection}{Section}{Sections}
\crefname{subsubsection}{Section}{Sections}
\Crefname{subsubsection}{Section}{Sections}
\crefname{algorithm}{Algorithm}{Algorithms}
\Crefname{algorithm}{Algorithm}{Algorithms}

\hypersetup{hidelinks}

\graphicspath{{./}}
\usepackage{array,tabularx}
\usepackage{caption}
\usepackage{placeins}
\AtBeginDocument{\setlength{\bibsep}{0pt plus 0.3ex}}
\AtBeginEnvironment{thebibliography}{%
  \setlength{\itemsep}{0pt plus 0.3ex}%
  \setlength{\parsep}{0pt}%
  \setlength{\parskip}{0pt}}

\newcolumntype{Y}{>{\raggedright\arraybackslash}X}
\newcolumntype{Z}{>{\centering\arraybackslash}X}
\newcolumntype{M}[1]{>{\hsize=#1\hsize\centering\arraybackslash}X}
\newcolumntype{C}[1]{>{\centering\arraybackslash}p{#1}}
\DeclareCaptionFont{manuscript}{\fontsize{9}{11}\selectfont}
\newcommand{\manuscripttablefont}{\rmfamily}
\newcommand{\manuscripttablestyle}{%
  \manuscripttablefont
  \linespread{1}%
  \fontsize{9}{11}\selectfont
  \setlength{\tabcolsep}{3pt}%
  \renewcommand{\arraystretch}{1.16}}
\AtBeginEnvironment{table}{\manuscripttablestyle}
\AtBeginEnvironment{table*}{\manuscripttablestyle}
\AtBeginEnvironment{tabularx}{\manuscripttablestyle}

\newcommand{\tablenote}[1]{%
  \par\vspace{3pt}%
  {\manuscripttablefont\linespread{1.05}\fontsize{8}{10}\selectfont
   \raggedright #1\par}}
\AtBeginEnvironment{algorithmic}{%
  \manuscripttablefont\linespread{1.08}\fontsize{9}{11}\selectfont}


\newcommand{\manuscriptfigure}[2]{\includegraphics[width=\linewidth]{#1}}

\begin{document}

\begin{frontmatter}

\title{Online reinforcement learning of a flow-matching prior for generative aerodynamic design of an eVTOL}

\author[aff1]{Xike Zhang}
\author[aff2]{Yi Chen}
\author[aff2]{Menghua Duan}
\author[aff3]{Lei Chen}
\author[aff1]{Kecheng Xu}
\author[aff1]{Hao Li\corref{cor1}}
\ead{haolee0928@163.com}
\cortext[cor1]{Corresponding author.}
\author[aff1]{Jun Yang}
\affiliation[aff1]{organization={Shenzhen Institute for Advanced Study, University of Electronic Science and Technology of China},
                   city={Shenzhen},
                   state={Guangdong},
                   postcode={518000},
                   country={China}}
\affiliation[aff2]{organization={China Automotive Engineering Research Institute Co., Ltd.},
                   city={Chongqing},
                   country={China}}
\affiliation[aff3]{organization={Department of Aircraft Design and Certification, Moscow Aviation Institute (National Research University)},
                   city={Moscow},
                   postcode={125993},
                   country={Russia}}

\begin{abstract}
The aerodynamic design of electric vertical take-off and landing (eVTOL) aircraft is
characterized by a high-dimensional design space and costly numerical
analysis. Pure reinforcement learning must explore this space from an
uninformative initial policy, whereas an offline generative model cannot acquire
new aerodynamic information beyond its training data. This work combines the
two paradigms by pretraining a flow-matching model on feasible airframe designs
and subsequently fine-tuning its design distribution through online
reinforcement learning. Online learning treats a complete airframe as a
single-step action, with the multiple reference frame quasi-steady vortex lattice
method (MRF-VLM) in VSPAERO returning a reward signal. To handle tight black-box evaluation budgets and heavy-tailed reward outliers
without fitting a value function, this study proposes a bounded
advantage-weighted flow-matching update (Bounded-AWR) that retains
deterministic flow-matching sampling while preventing weight collapse onto
isolated outliers. Under an equal online evaluation budget, time-accurate
unsteady vortex lattice method (UVLM) evaluations show that Bounded-AWR raises
the mean unsteady lift-to-drag ratio of generated airframes from 22.76 for the
pretrained prior to 65.25, surpassing five competing online update methods.
Across a common set of candidate configurations, MRF-VLM and UVLM reach 84.3\%
pairwise rank agreement with a top-quartile selection-induced performance loss
of 1.33, confirming that low-fidelity feedback reliably guides global
distribution shift. Within high-performing subsets, however, declining rank
agreement and rising selection loss identify the local reliability boundary of
low-fidelity training.
\end{abstract}

\begin{keyword}
eVTOL \sep Generative design \sep Flow matching \sep Reinforcement learning \sep Aerodynamic optimization
\end{keyword}

\end{frontmatter}

\section{Introduction}
\label{sec:introduction}

The aerodynamic efficiency of electric vertical take-off and landing (eVTOL) is a primary factor in their range 
and energy consumption~\cite{chauhan2020evtol,evtolpathways2025}. Conceptual design therefore requires repeated 
aerodynamic evaluation of candidate three-dimensional configurations, for example in terms of the lift-to-drag 
ratio ($L/D$). For a representative three-dimensional aircraft configuration, high-resolution aerodynamic and 
adjoint analyses can consume hundreds to thousands of core-hours, with a full optimization campaign 
exceeding ten thousand core-hours~\cite{lyu2015crm}. Only a limited number of designs can consequently be 
examined within a given computational budget.

Conventional aerodynamic design formulates this process as iterative optimization. Gradient-based methods, 
including adjoint methods, provide efficient local search but remain sensitive to the initial design and may 
converge to local optima~\cite{martins2022optimization}. Gradient-free methods such as genetic algorithms and 
particle swarm optimization accommodate black-box objectives, although they may require 
many aerodynamic analyses~\cite{li2022mlaso}. Bayesian optimization uses a surrogate 
and an infill criterion to allocate high-cost aerodynamic analyses more efficiently~\cite{jones1998ego,yondo2018surrogate}. 
For a fixed scalarization of multiple objectives, these methods seek an optimized design rather than a reusable sampling 
distribution. The trade-offs among aerodynamic efficiency, energy consumption and economics vary with the objective 
weights~\cite{evtolpathways2025}, so different designs must be obtained through repeated optimization. Recent eVTOL 
co-design also reduces the computational cost of coupled vehicle and trajectory optimization through adaptive 
time-grid refinement~\cite{Zhou2026}. Generative inverse design instead models a design distribution and can 
produce multiple candidates for a given performance specification~\cite{glaws2022inn,wang2022ihgan}.

Early generative approaches to aerodynamic inverse design included conditional variational autoencoders 
and hybrid adversarial models for generating target wall Mach-number distributions and reconstructing 
supercritical airfoils~\cite{wang2022supercritical}. Generative adversarial networks (GANs) parameterized 
smooth airfoil manifolds for aerodynamic shape design~\cite{chen2020beziergan}, and inverse neural mappings 
trained on potential-flow data generated three-dimensional wings from target aerodynamic coefficients~\cite{yang2026wing3d}. 
Conditional generation was extended to three-dimensional nacelles~\cite{nacelle2026} and coupled aerodynamic--stealth 
objectives for flying-wing aircraft~\cite{li2026}. 
Although conditional generators capture one-to-many inverse mappings within the training support, extrapolating beyond well-sampled 
regions still requires direct aerodynamic verification.

Diffusion models provide another route to conditional aerodynamic generation. Latent diffusion models enabled 
two-dimensional airfoil generation and design-space exploration from limited training samples~\cite{wei2026diffgeo}, 
while conditional denoising diffusion probabilistic models (DDPMs) scaled to tens of thousands of airfoils using 
classifier-free guidance and multi-objective sampling~\cite{airfoilddpm2026}. Multi-point aerodynamic inverse design 
incorporates performance at several design points into the conditioning variables~\cite{pofmultipoint2025}, 
whereas velocity-prediction diffusion models have extended conditional generation to three-dimensional aircraft 
geometries~\cite{vpldm2026}. 
Flow matching provides an alternative generative process by learning a continuous-time velocity field~\cite{lipman2023flow}. 
Yang et al.~\cite{dflowsur2025} propagated differentiable surrogate gradients through the flow-matching path to improve 
three-dimensional wing performance, and diagonal flow matching used uncertainty measures to identify unreliable or 
out-of-distribution target conditions~\cite{diagcfm2026}.

The applicability of these data-driven methods depends on the available data and their analysis fidelity. 
OptiWing3D contains 776 three-dimensional wing designs with 1,552 Reynolds-averaged Navier--Stokes (RANS) 
simulations~\cite{optiwing3d2025}. Vatani et al.~\cite{vatani2025tripoptimizer} trained the TripOptimizer 
three-dimensional generative framework on 8,000 vehicle geometries with steady RANS drag simulations, whereas 
AircraftVerse contains 27,714 air-vehicle designs, including vertical take-off and landing 
configurations~\cite{aircraftverse2023}. The OptiWing3D study showed that the optimality, size, 
fidelity and diversity of the training data all limit generative design models~\cite{optiwing3d2025}. 
Surrogate and multifidelity methods can reduce the number of high-fidelity aerodynamic 
computations~\cite{zhang2021mfdnn,toal2023mfkriging}. When coupled to conventional optimization, 
however, a surrogate does not change the underlying point-optimization formulation, and the result 
remains dependent on the initial design and design-space bounds~\cite{lye2021ismo,zhang2026mfms}.

Recent studies have used performance feedback to modify pretrained generative distributions. 
Flow-GRPO applied online policy-gradient fine-tuning to flow-matching models and used a 
Kullback--Leibler (KL) divergence constraint to limit degradation in image quality and diversity~\cite{flowgrpo2025}. 
In engineering design, one-step goal-conditioned proximal policy optimization learned a 
distribution of lattice candidates from feedback supplied by a fixed surrogate. Under a common 
surrogate-computation budget, it matched the target-hit rate of the covariance matrix adaptation 
evolution strategy while producing more distinct topologies~\cite{latticeqd2026}. Reward-directed 
diffusion instead used a gradient-boosted tree surrogate as the reward model and fine-tuned a DDPM 
by reward-weighted maximum likelihood~\cite{rdd2026}. Surrogate-assisted reinforcement learning has 
also been used to optimize discrete cooling-hole layouts in aerothermal design~\cite{Xu2026}. These 
studies offer different routes for improving candidate distributions through performance feedback, 
with pretrained generative models providing a structured initial policy for online updates.

Aerodynamic reinforcement learning has also used direct solver feedback. Viquerat et al. generated 
two-dimensional B\'ezier shapes directly coupled with Navier--Stokes simulations~\cite{viquerat2021drl}, 
whereas Scavella et al. generated and evaluated airfoils through single-step proximal policy optimization 
with XFOIL~\cite{scavella2025airfoil}. Other generative airfoil studies used aerodynamic analysis to filter 
candidates~\cite{airfoildm_enc2026} or augment the dataset~\cite{cddpm2025}. Building on these studies, the 
present work uses a pretrained flow-matching model as a three-dimensional airframe design prior and 
progressively improves its generative distribution through newly acquired aerodynamic evaluations, 
reducing the cost of exploration from a randomly initialized policy in a high-dimensional design space.

The offline aerodynamic generation studies discussed above commonly train models on precomputed 
aerodynamic labels and then independently re-evaluate a small number of selected candidates. 
Selected three-dimensional inverse designs were re-analyzed with computational fluid dynamics~\cite{vpldm2026}, 
Vatani et al.~\cite{vatani2025tripoptimizer} re-simulated optimized vehicle geometries using high-resolution 
RANS calculations, and Keramati et al.~\cite{rdd2026} validated high-reward airfoil samples in XFOIL alongside 
representative surface-pressure distributions. Studies also differ in how they compare generated distributions, 
using kernel two-sample statistics such as maximum mean discrepancy~\cite{gretton2012kernel} alongside diversity 
measures across generated designs~\cite{optiwing3d2025}. Evaluating online distribution refinement therefore 
requires going beyond isolated best candidates to jointly examine paired sample-level gains, batch-level 
distributions, valid-solution rates and parameter-space variance retention under consistent solver settings.

Optimization methods also differ in whether they require calibrated scalar objectives or only relative 
candidate orderings. Preference-based reinforcement learning can infer a scalar reward from relative 
judgments or use preferences to optimize a policy directly~\cite{wirth2017preference}. The direct 
preference-based policy optimization (DPPO) method of An et al. bypassed explicit reward modeling to 
learn a policy consistent with preferences~\cite{an2023dppo}. In surrogate-assisted evolutionary 
optimization, Harada used a pairwise ranking model to support candidate selection~\cite{harada2023ranking}. 
Relative rankings can therefore drive candidate screening and preference-based updates directly, whereas 
weighted regression updates remain sensitive to advantage magnitudes.

Multifidelity optimization has used cross-model correlations~\cite{li2024multifidelity,ren2026active} 
and rank agreement~\cite{li2024multifidelity} for fidelity management, together with model corrections 
and high-fidelity evaluations to control optimization error~\cite{peherstorfer2018multifidelity}. From 
an optimization standpoint, a low-fidelity model guides design search toward a higher-fidelity target 
primarily by preserving the relative trend between design changes and performance responses, rather than 
by matching absolute predictions. Over a set of candidate designs, this trend preservation manifests 
directly as rank agreement between evaluation models. Advantage magnitudes also enter the sample weights 
in advantage-weighted updates~\cite{peng2019awr}, so rank agreement alone does not imply identical policy 
updates. Nevertheless, rank agreement quantifies how accurately low-fidelity feedback preserves optimization 
directions, and pairing it with the performance loss incurred under low-fidelity selection identifies where 
low-fidelity training ceases to be reliable.
\begin{figure*}[htb]
  \centering
  \manuscriptfigure{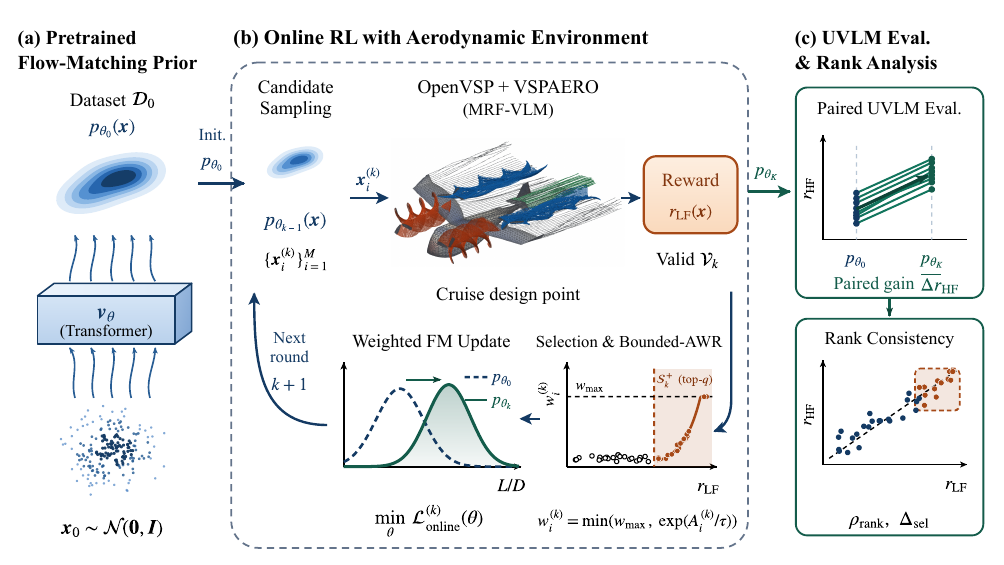}{50mm}
  \caption{Two-stage generative aerodynamic design framework and independent
  cross-fidelity verification: (a) offline flow-matching prior pretraining; (b)
  online advantage-weighted reinforcement learning; (c) post-training UVLM
  evaluation and rank-consistency analysis.}
  \label{fig:silfm-overview}
\end{figure*}
Motivated by these gaps, 
this work develops an online reinforcement-learning framework 
initialized from an unconditional flow-matching design prior over a 72-dimensional 
eVTOL design space, together with systematic ablations on velocity-backbone architectures and offline 
biasing mechanisms. At a fixed cruise design point, each complete three-dimensional airframe is 
treated as a single-step action evaluated by the multiple reference frame quasi-steady vortex 
lattice method (MRF-VLM) in VSPAERO~\cite{du2025vspaero}. A critic-free bounded advantage-weighted 
flow-matching update (Bounded-AWR) refines the generative distribution directly from black-box 
rewards and is benchmarked against five representative online flow-matching update schemes under 
an equal evaluation budget. Generated airframes are then evaluated with the unsteady 
vortex lattice method (UVLM)~\cite{ingraham2024proprotor,niu2026uvlm}, and paired aerodynamic 
evaluations across candidate subsets establish a reliability criterion for low-fidelity training 
centered on pairwise rank agreement and selection-induced performance loss.

The remainder of this paper is organized as follows. \Cref{sec:methodology} formulates the 
two-level vortex-lattice hierarchy, the pretrained flow-matching prior, the Bounded-AWR update 
and the cross-fidelity diagnostic metrics, while \cref{sec:case-setup} details the 72-dimensional 
airframe parameterization, solver settings and pretraining dataset. \Cref{sec:results} presents 
the comparative baselines, offline prior ablations, online training comparisons, UVLM evaluations and cross-fidelity rank analysis, 
and \cref{sec:conclusion} concludes the paper.
\section{Methodology}
\label{sec:methodology}

\subsection{Problem formulation and method overview}
\label{sec:problem-formulation}
\label{sec:aerodynamic-methods}

Let $\boldsymbol{x}\in\mathcal{X}\subset\mathbb{R}^{d}$ denote a
$d$-dimensional continuous geometric design vector and define the constructive
OpenVSP geometric mapping~\cite{mcdonald2022openvsp}
\begin{equation}
  \mathcal{G}:\boldsymbol{x}\mapsto\Omega(\boldsymbol{x}),
  \label{eq:geometry-map}
\end{equation}
where $\Omega(\boldsymbol{x})$ represents a complete three-dimensional eVTOL
assembled from six component groups: the main wing,
horizontal tail, vertical tail, fuselage, tractor propellers and lift rotors.
Details of eVTOL benchmark are introduced in Section \ref{sec:case-setup}. 

At a prescribed cruise design point, the objective is to learn a
generative model $p_{\theta}(\boldsymbol{x})$ initialized from feasible
configurations such that independently sampled designs achieve substantially
higher cruise airframe lift-to-drag ratios ($L/D$) than samples from the
initial prior.

\Cref{fig:silfm-overview} outlines the proposed two-stage generative aerodynamic
design method together with its independent cross-fidelity verification
procedure, detailed in
\cref{sec:fm-prior,sec:online-refinement,sec:rank-consistency}. In the first
design stage (\cref{fig:silfm-overview}(a)), a Transformer velocity network
$\boldsymbol{v}_{\theta}$ is pretrained offline on a dataset $\mathcal{D}_0$ of
feasible configurations to transport standard Gaussian noise
$\boldsymbol{x}_0\sim\mathcal{N}(\boldsymbol{0},\boldsymbol{I})$ into an
initial design prior $p_{\theta_0}(\boldsymbol{x})$ that captures
cross-component geometric couplings. In the second design stage
(\cref{fig:silfm-overview}(b)), online single-step reinforcement learning is
initialized at $p_{\theta_0}$ and proceeds over rounds $k=1,\dots,K$. At round
$k$, the current model $p_{\theta_{k-1}}(\boldsymbol{x})$ generates $M$
candidate configurations $\{\boldsymbol{x}_i^{(k)}\}_{i=1}^{M}$ for cruise
aerodynamic analysis in the coupled OpenVSP and VSPAERO MRF-VLM environment,
yielding low-fidelity rewards $r_{\mathrm{LF}}(\boldsymbol{x}_i^{(k)})$ over the
converged feasible index set $\mathcal{V}_k$ (labeled $\text{Valid }\mathcal{V}_k$
in \cref{fig:silfm-overview}(b)). Upper-quantile selection retains the top-$q$
subset $\mathcal{S}_k^+$, assigns bounded exponential weights
$w_i^{(k)}=\min(w_{\max},\exp(A_i^{(k)}/\tau))$ with temperature $\tau$ and
upper cap $w_{\max}$, and minimizes the weighted flow-matching loss
$\mathcal{L}_{\mathrm{online}}^{(k)}(\theta)$ to shift the generative
distribution toward higher-$L/D$ regions, returning $p_{\theta_K}$ after $K$
rounds. For post-training verification (\cref{fig:silfm-overview}(c)),
time-accurate UVLM simulations evaluate paired configurations generated from
shared initial Gaussian vectors under $p_{\theta_0}$ and $p_{\theta_K}$ using
the unsteady reference metric $r_{\mathrm{HF}}$ to quantify the mean paired gain
$\overline{\Delta r}_{\mathrm{HF}}$, and combine $r_{\mathrm{LF}}$ with
$r_{\mathrm{HF}}$ to evaluate pairwise rank agreement $\rho_{\mathrm{rank}}$ and
selection-induced performance loss $\Delta_{\mathrm{sel}}$ across candidate
subsets.

To ensure physical consistency between online learning
(\cref{fig:silfm-overview}(b)) and post-training unsteady verification
(\cref{fig:silfm-overview}(c)), both analyses share a common potential-flow
discretization in VSPAERO~\cite{katz2001lowspeed,sheridan2021vspaero}. At both
fidelity levels, the main wing, horizontal and vertical tails, and rotor and
propeller blades are discretized into thin-surface vortex-lattice elements
coupled with thick-surface fuselage panels within an incompressible
potential-flow formulation; total drag combines far-field Trefftz-plane induced
drag with flat-plate skin-friction drag estimates, supporting comparative
configuration assessment in attached flow, where VSPAERO's propeller--wing
interaction predictions have been benchmarked against RANS
simulations~\cite{sheridan2021vspaero}. At the cruise design point, feasible
configurations must pass external geometric-interference checks, iterative
wake-convergence criteria and force-convergence checks while
satisfying $\overline{C}_L^{m}>0$ and $\overline{C}_D^{m}>0$. Both aerodynamic models account for the influence of 
the wake and the integration of the surface pressure when computing lift and drag,
normalized by each candidate's main-wing reference area
$S_{\mathrm{w}}(\boldsymbol{x})$:
\begin{equation}
  r_{m}(\boldsymbol{x})
  =\frac{\overline{C}_L^{m}(\boldsymbol{x})}
  {\overline{C}_D^{m}(\boldsymbol{x})},
  \qquad m\in\{\mathrm{LF},\mathrm{HF}\},
  \label{eq:valid-reward}
\end{equation}
where the overline denotes averaged aerodynamic coefficients, $m=\mathrm{LF}$ denotes the quasi-steady MRF-VLM reward
$r_{\mathrm{LF}}(\boldsymbol{x})$ used during online learning and $m=\mathrm{HF}$
denotes the time-accurate UVLM reference lift-to-drag ratio
$r_{\mathrm{HF}}(\boldsymbol{x})$ used for independent unsteady evaluation.
Tractor propellers and lift rotors operate at prescribed cruise advance ratios
to introduce coupled slipstream and wake interference without optimizing shaft
power directly; operating conditions and discretization settings are detailed in
\cref{sec:aerodynamic-model}.

\subsection{Pretrained flow-matching design prior}
\label{sec:fm-prior}

\begin{figure}[!tb]
  \centering
  \manuscriptfigure{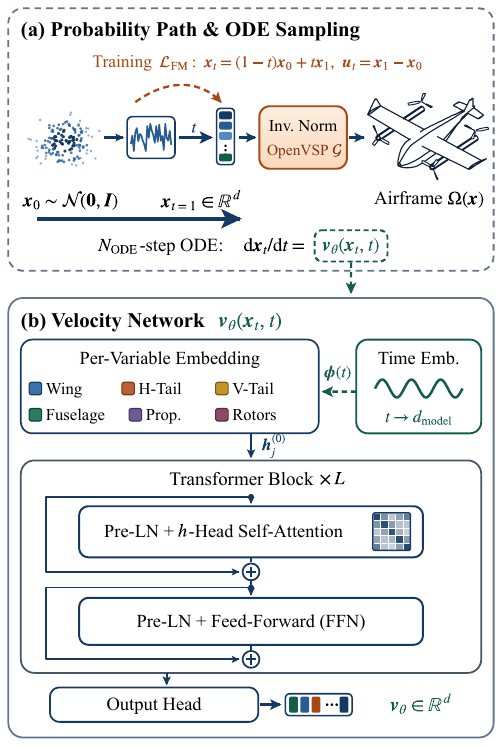}{46mm}
  \caption{Architecture of the flow-matching design prior: (a) linear
  probability path and ODE sampling; (b) per-variable Transformer velocity
  network.}
  \label{fig:flow-matching-model}
\end{figure}

In the first design stage (\cref{fig:silfm-overview}(a)), offline pretraining
learns a continuous generative prior over $\mathcal{D}_0$ using the
probability-path and velocity-network formulation illustrated in
\cref{fig:flow-matching-model}. After componentwise standardization over the
pretraining set, let $\boldsymbol{x}_1=\tilde{\boldsymbol{x}}\in\mathbb{R}^{d}$
denote a normalized configuration drawn from $\mathcal{D}_0$ and let
$\boldsymbol{x}_0\sim\mathcal{N}(\boldsymbol{0},\boldsymbol{I})$. Following
Lipman et al.~\cite{lipman2023flow}, the linear probability path over
$t\in[0,1]$ (\cref{fig:flow-matching-model}(a)) is defined as
\begin{equation}
  \boldsymbol{x}_t=(1-t)\boldsymbol{x}_0+t\boldsymbol{x}_1,
  \qquad t\sim\mathcal{U}(0,1),
  \label{eq:fm-path}
\end{equation}
with sample-conditional target velocity
$\boldsymbol{u}_t=\boldsymbol{x}_1-\boldsymbol{x}_0$. The parametric velocity
network $\boldsymbol{v}_{\theta}(\boldsymbol{x}_t,t)\in\mathbb{R}^{d}$ is
trained offline by minimizing the mean-squared regression objective
\begin{equation}
  \mathcal{L}_{\mathrm{FM}}(\theta;\mathcal{D}_0)
  =\mathbb{E}\!\left[
  \left\lVert\boldsymbol{v}_{\theta}(\boldsymbol{x}_t,t)
  -(\boldsymbol{x}_1-\boldsymbol{x}_0)\right\rVert_2^2\right],
  \label{eq:fm-loss}
\end{equation}
where the expectation is taken over $\boldsymbol{x}\sim\mathcal{D}_0$,
$\boldsymbol{x}_0$ and $t$.

Three velocity-network architectures are compared in
\cref{sec:results-pretraining}: feature-wise linear
modulation multilayer perceptrons (FiLM-MLP), one-dimensional residual
convolutional networks (1D-ResNet) and Transformers. As illustrated in
\cref{fig:flow-matching-model}(b), the default Transformer architecture applies
coordinate-wise linear embedding across all $d$ scalar design variables
$x_{t,j}$. 
A sinusoidal time-embedding module
maps $t$ to a vector $\boldsymbol{\phi}(t)\in\mathbb{R}^{d_{\mathrm{model}}}$
added across all variable channels:
\begin{equation}
  \boldsymbol{h}_j^{(0)}
  =x_{t,j}\boldsymbol{w}_j+\boldsymbol{b}_j+\boldsymbol{p}_j+\boldsymbol{\phi}(t),
  \qquad j=1,\dots,d,
  \label{eq:token-embed}
\end{equation}
where $\boldsymbol{w}_j,\boldsymbol{b}_j\in\mathbb{R}^{d_{\mathrm{model}}}$ are
coordinate-specific affine weights and biases and
$\boldsymbol{p}_j\in\mathbb{R}^{d_{\mathrm{model}}}$ is a learned
variable-identity embedding. The token sequence
$\{\boldsymbol{h}_j^{(0)}\}_{j=1}^{d}$ is processed by $L$ stacked Transformer
blocks (\cref{fig:flow-matching-model}(b)), each combining pre-layer
normalization, $h$-head self-attention and a position-wise feed-forward network
(FFN) with residual connections to capture long-range cross-component geometric
couplings, followed by a coordinate-wise linear output projection that maps the
final hidden states to
$\boldsymbol{v}_{\theta}(\boldsymbol{x}_t,t)\in\mathbb{R}^{d}$. Default
pretraining omits operating-condition inputs and offline performance weighting
to preserve broad geometric coverage, with conditional and performance-biased
variants evaluated in \cref{sec:results-pretraining}.

During sample generation (\cref{fig:silfm-overview}(a) and
\cref{fig:flow-matching-model}(a)), initial Gaussian noise
$\boldsymbol{x}_0\sim\mathcal{N}(\boldsymbol{0},\boldsymbol{I})$ is transported
from $t=0$ to $t=1$ by integrating the deterministic ordinary differential
equation (ODE)
\begin{equation}
  \frac{\mathrm{d}\boldsymbol{x}_t}{\mathrm{d}t}
  =\boldsymbol{v}_{\theta}(\boldsymbol{x}_t,t),
  \qquad \boldsymbol{x}_{t=0}=\boldsymbol{x}_0,
  \label{eq:fm-ode}
\end{equation}
via $N_{\mathrm{ODE}}$ uniform forward-Euler steps of step size
$\Delta t=1/N_{\mathrm{ODE}}$ at discrete times $t_l=l\,\Delta t$:
\begin{equation}
  \boldsymbol{x}_{t_{l+1}}
  =\boldsymbol{x}_{t_l}+\Delta t\,\boldsymbol{v}_{\theta}(\boldsymbol{x}_{t_l},t_l),
  \qquad l=0,\dots,N_{\mathrm{ODE}}-1,
  \label{eq:euler-step}
\end{equation}
yielding the terminal normalized vector
$\boldsymbol{x}_{t=1}\in\mathbb{R}^{d}$. Inverse standardization recovers the
physical design vector $\boldsymbol{x}\in\mathcal{X}$, which OpenVSP maps via
$\mathcal{G}$ to the three-dimensional aircraft configuration
$\Omega(\boldsymbol{x})$. Let $p_{\theta}(\boldsymbol{x})$ denote the
push-forward distribution over $\mathcal{X}$ induced by transporting
$\boldsymbol{x}_0\sim\mathcal{N}(\boldsymbol{0},\boldsymbol{I})$ through
$\boldsymbol{v}_{\theta}$ and inverse standardization; the pretrained parameters
$\theta_0$ define the initial design prior $p_{\theta_0}(\boldsymbol{x})$,
providing a geometrically compatible starting distribution for online learning.

\subsection{Online aerodynamic environment and bounded advantage-weighted updates}
\label{sec:online-refinement}

In the second design stage (\cref{fig:silfm-overview}(b)), online distribution
refinement is formulated as a single-step reinforcement-learning problem coupled
with a low-fidelity aerodynamic simulation
environment~\cite{scavella2025airfoil,latticeqd2026}. To support multi-round
batch evaluations within a modest computational budget, the online environment
uses MRF-VLM in VSPAERO~\cite{du2025arc}, corresponding to VSPAERO's
pseudo-steady rotating-blade formulation. Rather than advancing rotor azimuth angles
in physical time, MRF-VLM imposes steady rotational angular-velocity inflow
terms ($\boldsymbol{\omega}\times\boldsymbol{r}$) on the frozen-azimuth vortex
lattices of each tractor propeller and lift rotor at prescribed cruise advance
ratios, updating the coupled wake geometry and airframe surface loads through
steady wake-relaxation iterations. Under this stateless single-step
formulation, $p_{\theta_{k-1}}(\boldsymbol{x})$ serves directly as the
action-sampling distribution: integrating \cref{eq:euler-step} under
$\boldsymbol{v}_{\theta_{k-1}}$ and applying inverse standardization produces a
complete configuration $\boldsymbol{x}$ as a single-step action. The environment
builds $\Omega(\boldsymbol{x})$, executes MRF-VLM analysis, and terminates the
episode upon returning $r_{\mathrm{LF}}(\boldsymbol{x})$ from
\cref{eq:valid-reward}. Because intermediate ODE states $\boldsymbol{x}_t\ (t<1)$
do not represent physical geometries, neither intermediate step rewards nor
temporal discounting are required. Candidates failing geometric-interference or
iterative wake-convergence checks still count toward the evaluation budget and
are excluded from the converged feasible index set $\mathcal{V}_k$, without
requiring aerodynamic differentiability.
\begin{algorithm}[!tb]
  \caption{Online bounded advantage-weighted flow-matching training (Bounded-AWR).}
  \label{alg:bounded-awr}
  \begin{algorithmic}[1]
    \Require Pretrained parameters $\theta_0$; rounds $K$; candidates $M$; hyperparameters $q,\tau,w_{\max},T_{\mathrm{upd}}$
    \Ensure Updated model parameters $\theta_K$
    \For{$k = 1, \dots, K$}
      \For{$i = 1, \dots, M$}
        \State Sample $\boldsymbol{x}_0 \sim \mathcal{N}(\boldsymbol{0},\boldsymbol{I})$, integrate \cref{eq:euler-step} under $\boldsymbol{v}_{\theta_{k-1}}$ and apply inverse standardization to obtain $\boldsymbol{x}_i^{(k)}$
        \State Analyze $\Omega(\boldsymbol{x}_i^{(k)})$ at the cruise design point using MRF-VLM
      \EndFor
      \State Collect converged feasible index set $\mathcal{V}_k\subseteq\{1,\dots,M\}$ and select top-$q$ index subset $\mathcal{S}_k^+ \subseteq \mathcal{V}_k$
      \For{$i \in \mathcal{S}_k^+$}
        \State $\tilde{r}_i^{(k)} \leftarrow \min\!\left(r_{\mathrm{LF}}(\boldsymbol{x}_i^{(k)}),\; Q_{99}(\{r_{\mathrm{LF}}(\boldsymbol{x}_j^{(k)})\}_{j\in\mathcal{S}_k^+})\right)$
        \State $A_i^{(k)} \leftarrow \tilde{r}_i^{(k)} - \operatorname{median}_{j\in\mathcal{S}_k^+}(\tilde{r}_j^{(k)})$
        \State $w_i^{(k)} \leftarrow \min\!\left(w_{\max},\; \exp(A_i^{(k)}/\tau)\right)$
      \EndFor
      \State $\theta \leftarrow \theta_{k-1}$
      \For{$u = 1, \dots, T_{\mathrm{upd}}$}
        \State Sample index mini-batch $\mathcal{B}$ with replacement from $\mathcal{S}_k^+$, $\boldsymbol{x}_0 \sim \mathcal{N}(\boldsymbol{0},\boldsymbol{I})$ and $t \sim \mathcal{U}(0,1)$
        \State Update $\theta$ using AdamW on the self-normalized mini-batch estimate $\hat{\mathcal{L}}_{\mathrm{online}}^{(k)}(\theta;\mathcal{B})$ of \cref{eq:online-loss}
      \EndFor
      \State $\theta_k \leftarrow \theta$
    \EndFor
    \State \Return $\theta_K$
  \end{algorithmic}
\end{algorithm}

Starting from $p_{\theta_0}$, each online round $k\in\{1,\dots,K\}$ draws $M$
candidates $\{\boldsymbol{x}_i^{(k)}\}_{i=1}^{M}$ from
$p_{\theta_{k-1}}(\boldsymbol{x})$ and evaluates them with MRF-VLM to obtain
the converged feasible index set $\mathcal{V}_k\subseteq\{1,\dots,M\}$.
Upper-quantile candidate selection retains the top $q$-fraction of
$\mathcal{V}_k$, comprising $|\mathcal{S}_k^+|=\lceil q|\mathcal{V}_k|\rceil$
indices, to form the high-reward index subset
$\mathcal{S}_k^+\subseteq\mathcal{V}_k$. Across $\mathcal{S}_k^+$, rewards are
clipped at the 99th percentile to limit sensitivity to isolated numerical
outliers from quasi-steady wake relaxation:
\begin{equation}
  \tilde{r}_i^{(k)}
  =\min\!\left(r_{\mathrm{LF}}(\boldsymbol{x}_i^{(k)}),\;
  Q_{99}\!\left(\{r_{\mathrm{LF}}(\boldsymbol{x}_j^{(k)})\}_{j\in\mathcal{S}_k^+}\right)\right),
  \qquad i\in\mathcal{S}_k^+.
  \label{eq:reward-clip}
\end{equation}
Adapting advantage-weighted regression (AWR)~\cite{peng2019awr}, the
median-centered advantage $A_i^{(k)}$ and bounded exponential weight
$w_i^{(k)}$ are defined as
\begin{equation}
  \begin{aligned}
    A_i^{(k)} &= \tilde{r}_i^{(k)}-\operatorname{median}_{j\in\mathcal{S}_k^+}\!\left(\tilde{r}_j^{(k)}\right),\\
    w_i^{(k)} &= \min\!\left(w_{\max},\;\exp\!\left(\frac{A_i^{(k)}}{\tau}\right)\right),
  \end{aligned}
  \label{eq:awr-weight}
\end{equation}
where $\tau>0$ controls weight concentration toward higher-advantage candidates
and $w_{\max}>0$ bounds gradient variance against single-sample dominance.
Weight concentration across $\mathcal{S}_k^+$ is quantified by the effective
sample size (ESS):
\begin{equation}
  \mathrm{ESS}_k
  =\frac{\left(\sum_{i\in\mathcal{S}_k^+}w_i^{(k)}\right)^2}
  {\sum_{i\in\mathcal{S}_k^+}\left(w_i^{(k)}\right)^2}.
  \label{eq:ess}
\end{equation}

Round $k$ then updates the velocity network by minimizing the weighted
flow-matching regression objective over $\mathcal{S}_k^+$:
\begin{equation}
  \mathcal{L}_{\mathrm{online}}^{(k)}(\theta)
  =\frac{\sum_{i\in\mathcal{S}_k^+}w_i^{(k)}\,\ell_{\mathrm{FM}}(\theta;\boldsymbol{x}_i^{(k)})}
  {\sum_{i\in\mathcal{S}_k^+}w_i^{(k)}},
  \label{eq:online-loss}
\end{equation}
where
$\ell_{\mathrm{FM}}(\theta;\boldsymbol{x}_i^{(k)})=\mathbb{E}_{\boldsymbol{x}_0,t}\!\left[\lVert\boldsymbol{v}_{\theta}(\boldsymbol{x}_t,t)-(\tilde{\boldsymbol{x}}_i^{(k)}-\boldsymbol{x}_0)\rVert_2^2\right]$
is the per-sample loss along
$\boldsymbol{x}_t=(1-t)\boldsymbol{x}_0+t\tilde{\boldsymbol{x}}_i^{(k)}$ for the
standardized vector $\tilde{\boldsymbol{x}}_i^{(k)}$. Parameter optimization
executes $T_{\mathrm{upd}}$ AdamW gradient steps per round; each step draws an
index mini-batch $\mathcal{B}$ uniformly with replacement from
$\mathcal{S}_k^+$ together with Monte Carlo samples $(\boldsymbol{x}_0,t)$ to
evaluate the self-normalized mini-batch estimate
$\hat{\mathcal{L}}_{\mathrm{online}}^{(k)}(\theta;\mathcal{B})$ of
\cref{eq:online-loss}. The updated generative model $p_{\theta_k}$ shifts toward
higher $L/D$ relative to $p_{\theta_0}$ and serves as the sampling distribution
for round $k+1$ until $p_{\theta_K}$ is returned after $K$ rounds, as summarized
in \cref{alg:bounded-awr}.

\subsection{Unsteady VLM evaluation and rank-consistency analysis}
\label{sec:rank-consistency}

Following the two-stage design process, increases in the quasi-steady reward
$r_{\mathrm{LF}}$ alone cannot distinguish genuine aerodynamic improvements from
quasi-steady wake approximations (\cref{fig:silfm-overview}(c)). Post-training
verification therefore employs time-accurate free-wake
UVLM~\cite{katz2001lowspeed,ingraham2024proprotor,niu2026uvlm} on the identical
surface discretization and potential-flow formulation as a higher-fidelity
unsteady reference. UVLM advances tractor-propeller and lift-rotor blade
azimuth angles in physical time and freely convects and deforms the unsteady
vortex wake, resolving periodic helical slipstream wrapping over the main wing
and transient aft-rotor wake impingement on the empennage to yield the
final-revolution reference airframe lift-to-drag ratio
$r_{\mathrm{HF}}(\boldsymbol{x})$ via \cref{eq:valid-reward}.

To eliminate sampling variance across initial latent draws in
\cref{fig:silfm-overview}(c), paired UVLM verification uses common random
numbers: independent test Gaussian vectors
$\{\boldsymbol{z}_j\}_{j=1}^{N_{\mathrm{eval}}}$ unused during training are
mapped from identical initial states $\boldsymbol{x}_{t=0}=\boldsymbol{z}_j$ to
paired aircraft configurations $\hat{\boldsymbol{x}}_j^{(0)}$ and
$\hat{\boldsymbol{x}}_j^{(K)}$ under $p_{\theta_0}$ and $p_{\theta_K}$ via
\cref{eq:euler-step}, yielding per-sample paired gains
$\Delta r_{\mathrm{HF},j}=r_{\mathrm{HF}}(\hat{\boldsymbol{x}}_j^{(K)})-r_{\mathrm{HF}}(\hat{\boldsymbol{x}}_j^{(0)})$
at the cruise design point. Over the common converged index subset
$\mathcal{M}\subseteq\{1,\dots,N_{\mathrm{eval}}\}$ for which both paired
configurations yield converged UVLM solutions, the mean paired performance gain
is
\begin{equation}
  \overline{\Delta r}_{\mathrm{HF}}
  =\frac{1}{|\mathcal{M}|}\sum_{j\in\mathcal{M}}
  \!\left(r_{\mathrm{HF}}(\hat{\boldsymbol{x}}_j^{(K)})-r_{\mathrm{HF}}(\hat{\boldsymbol{x}}_j^{(0)})\right),
  \label{eq:paired-gain}
\end{equation}
isolating persistent unsteady aerodynamic improvement from initial latent
sampling variance.

Cross-fidelity ranking reliability (\cref{fig:silfm-overview}(c)) is further
quantified over a validation index set $\mathcal{C}=\{1,\dots,|\mathcal{C}|\}$
whose configurations $\boldsymbol{x}_i\ (i\in\mathcal{C})$ are analyzed by both
$r_{\mathrm{LF}}$ and $r_{\mathrm{HF}}$ at identical operating conditions. Over
the untied pair set
$\mathcal{P}(\mathcal{C})=\{(i,j)\in\mathcal{C}\times\mathcal{C}:i<j,\,r_{\mathrm{LF}}(\boldsymbol{x}_i)\neq r_{\mathrm{LF}}(\boldsymbol{x}_j),\,r_{\mathrm{HF}}(\boldsymbol{x}_i)\neq r_{\mathrm{HF}}(\boldsymbol{x}_j)\}$,
pairwise rank agreement is defined as
\begin{equation}
  \begin{aligned}
    \rho_{\mathrm{rank}}(\mathcal{C})
    =\frac{1}{|\mathcal{P}(\mathcal{C})|}\sum_{(i,j)\in\mathcal{P}(\mathcal{C})}
    \mathbf{1}\Bigl[&\bigl(r_{\mathrm{LF}}(\boldsymbol{x}_i)-r_{\mathrm{LF}}(\boldsymbol{x}_j)\bigr)\\
    &\times\bigl(r_{\mathrm{HF}}(\boldsymbol{x}_i)-r_{\mathrm{HF}}(\boldsymbol{x}_j)\bigr)>0\Bigr],
  \end{aligned}
  \label{eq:rank-agreement}
\end{equation}
where $\mathbf{1}[\cdot]$ denotes the indicator function and
$\tau_{\mathrm{K}}=2\rho_{\mathrm{rank}}-1$ relates $\rho_{\mathrm{rank}}$ to
Kendall's rank correlation in the absence of ties. Evaluating
$\rho_{\mathrm{rank}}(\mathcal{C})$ across progressively narrower top-ranked
high-$r_{\mathrm{LF}}$ subsets, as well as separately for
$\overline{C}_L^{m}$, $\overline{C}_D^{m}$ and $r_{m}$, isolates local rank
degradation and its force-component origin. Letting
$\mathcal{I}_{\mathrm{HF}}(\mathcal{C},n_{\mathrm{sel}})$ and
$\mathcal{I}_{\mathrm{LF}}(\mathcal{C},n_{\mathrm{sel}})$ denote the index
subsets of the top $n_{\mathrm{sel}}=\lceil q|\mathcal{C}|\rceil$ configurations
in $\mathcal{C}$ ranked by $r_{\mathrm{HF}}$ and $r_{\mathrm{LF}}$, respectively,
the selection-induced performance loss relative to direct UVLM selection is
\begin{equation}
  \Delta_{\mathrm{sel}}(\mathcal{C},n_{\mathrm{sel}})
  =\frac{1}{n_{\mathrm{sel}}}\sum_{i\in\mathcal{I}_{\mathrm{HF}}(\mathcal{C},n_{\mathrm{sel}})}r_{\mathrm{HF}}(\boldsymbol{x}_i)
  -\frac{1}{n_{\mathrm{sel}}}\sum_{j\in\mathcal{I}_{\mathrm{LF}}(\mathcal{C},n_{\mathrm{sel}})}r_{\mathrm{HF}}(\boldsymbol{x}_j)
  \ge 0.
  \label{eq:selection-loss}
\end{equation}
Jointly tracking $\rho_{\mathrm{rank}}(\mathcal{C})$ and
$\Delta_{\mathrm{sel}}(\mathcal{C},n_{\mathrm{sel}})$ across candidate subsets
identifies both why high global rank agreement suffices for broad generative
distribution shifts and where local rank degradation in top-ranked subsets
requires switching to higher-fidelity aerodynamic analysis.
\section{eVTOL configuration benchmark and aerodynamic solver}
\label{sec:case-setup}

\subsection{eVTOL configuration parameterization}
\label{sec:design-space}

\begin{figure*}[t]
  \centering
  \manuscriptfigure{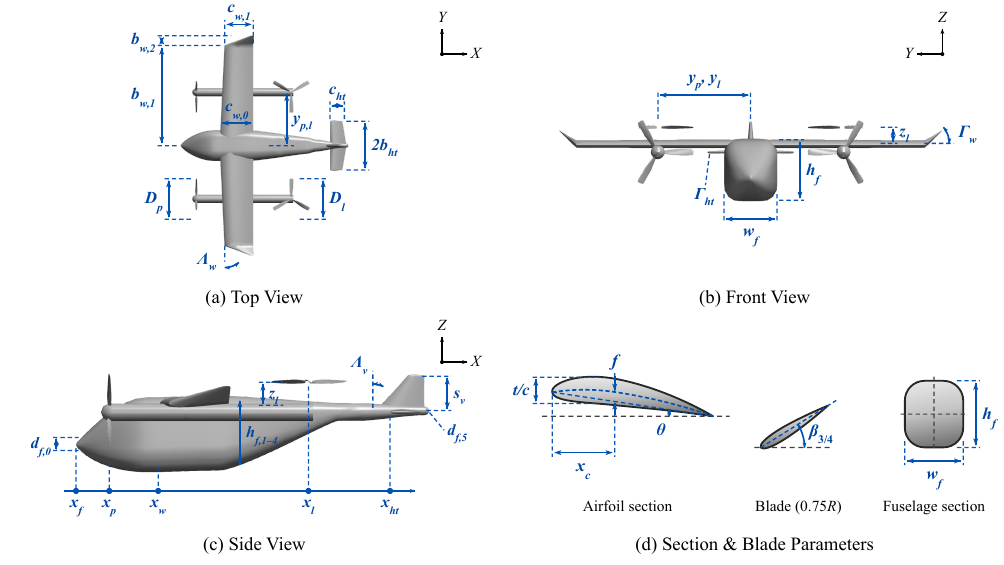}{66mm}
  \caption{eVTOL configuration and 72-dimensional
  component-level geometric parameterization.}
  \label{fig:design-parameterization}
\end{figure*}

\cref{fig:design-parameterization} illustrates a fixed-topology eVTOL configuration
comprising a fuselage, main wing, horizontal and vertical tails, a bilateral
pair of twin-boom-mounted lift rotors and a bilateral pair of tractor propellers. 
The reference OpenVSP model has a main-wing area of
$S_{\mathrm{w,ref}}=\SI{3.98}{\metre\squared}$, a span of
$b_{\mathrm{w,ref}}=\SI{5.52}{\metre}$ and an aspect ratio of
$AR_{\mathrm{w,ref}}=7.27$, with a \SI{40}{\degree} winglet dihedral. 
Lifting surfaces use NACA four-digit sections, and the
rotors and propellers are three-bladed counter-rotating units
($N_{\mathrm{b}}=3$, $c/R=0.1754$), with bilateral components sharing identical
variables. As summarized in \cref{tab:design-variables}, the 72 continuous
design variables parameterize lifting-surface planforms, airfoil sections and
placement, fuselage cross-sections and reference position, and rotor and
propeller diameters, blade pitch angles and placement. Twin-boom lateral
placement is linked to the shared rotor--propeller spanwise station $y_{p,l}$, and complete variable definitions, reference
values and initial sampling bounds are listed in \cref{tab:a1-variables}. Variables are defined in
physical geometric units and standardized componentwise across the pretraining
training split $\mathcal{D}_{\mathrm{train}}$ prior to flow-matching training.

\begin{table}[!tb]
  \centering
  \caption{Continuous design variables and their dimensions.}
  \label{tab:design-variables}
  \begin{tabularx}{\linewidth}{@{}p{0.27\linewidth}YC{0.12\linewidth}@{}}
    \toprule
    Component & Variables & Dim. \\
    \midrule
    Main wing & Spanwise planform, airfoil sections and placement & 27 \\
    Horizontal tail & Planform, airfoil sections and placement & 17 \\
    Vertical tail & Planform, airfoil sections and placement & 6 \\
    Fuselage & Cross-section dimensions and reference position & 12 \\
    Tractor propellers & Diameter, blade pitch and placement & 5 \\
    Lift rotors & Diameter, blade pitch and placement & 5 \\
    \midrule
    Total & & 72 \\
    \bottomrule
  \end{tabularx}
\end{table}

\begin{figure*}[!p]
  \centering
  \manuscriptfigure{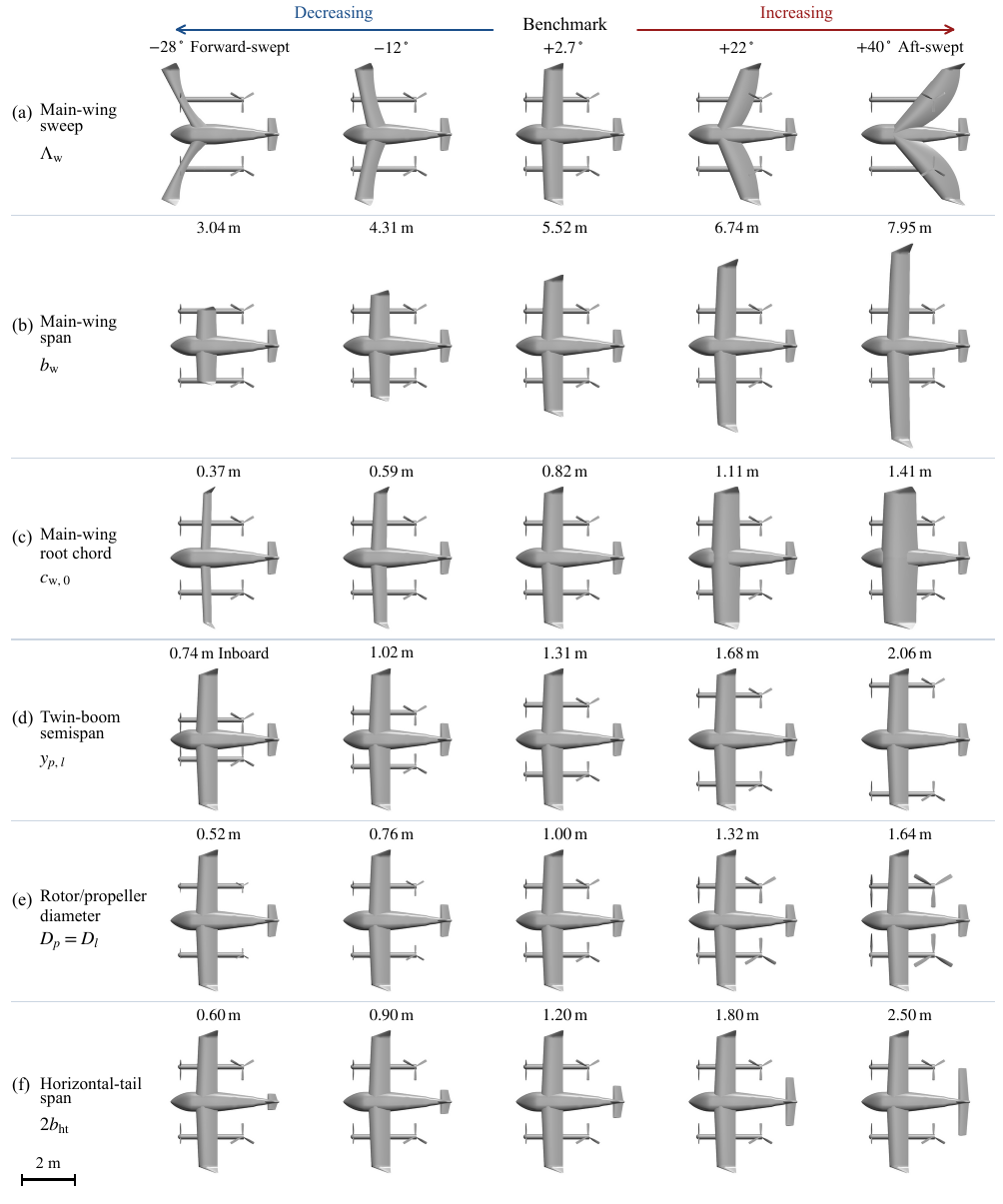}{204mm}
  \caption{Top-view three-dimensional parametric geometric variation across six
  representative design variables around the benchmark configuration.}
  \label{fig:parameter-morphing}
\end{figure*}

The initial Latin-hypercube bounds define the sampling domain of the pretraining
dataset rather than a hard truncation on the online generative model. As illustrated in \cref{fig:parameter-morphing}, the OpenVSP parameterization
generates smooth three-dimensional airframe geometries across wide variations in
wing sweep, span, root chord, twin-boom semispan, rotor and propeller diameter,
and horizontal-tail span. Candidates extending beyond the initial bounds during
online learning are not discarded a priori, but are screened under the same
geometric-validity and solver-convergence criteria as designs within the initial bounds.
Inter-component interference is detected using OpenVSP external-interference
analysis. Axis-aligned bounding boxes first filter non-intersecting component
pairs, after which surface intersections, containment and interference volumes
are evaluated while distinguishing intended structural junctions, such as the
wing--fuselage attachment, from non-physical overlap.

\subsection{Cruise design point and aerodynamic solver}
\label{sec:aerodynamic-model}

Both online reinforcement learning and unsteady aerodynamic evaluation are
conducted at a fixed cruise design point. The
freestream conditions, rotor and propeller operating states and discretization
settings for the two vortex-lattice fidelity levels~\cite{du2025vspaero,ingraham2024proprotor} are listed in
\cref{tab:solver-settings}. The rotor or propeller advance ratio is defined as
\begin{equation}
  J = \frac{V_{\infty}}{nD},
  \label{eq:advance-ratio}
\end{equation}
where $n$ and $D$ denote rotational speed and diameter, respectively. At this
cruise design point, $J_{\mathrm{prop}}=0.93$ prescribes a thrusting cruise
propeller state, whereas $J_{\mathrm{lift}}=2.95$ retains edgewise rotation of
the aft lift rotors to capture coupled slipstream and residual rotor-wake
interference within a unified blade-resolved model.

\begin{table}[!tb]
  \centering
  \caption{Cruise design point and two-level VSPAERO solver settings.}
  \label{tab:solver-settings}
  \begin{tabularx}{\linewidth}{@{}C{0.18\linewidth}YC{0.26\linewidth}@{}}
    \toprule
    Symbol & Definition & Value \\
    \midrule
    $V_{\infty}$ & Freestream speed & \SI{50}{\metre\per\second} \\
    $\alpha$ & Angle of attack & \SI{2}{\degree} \\
    $Re_{\mathrm{ref}}$ & Reference chord Reynolds number & $2.0\times 10^{6}$ \\
    $J_{\mathrm{lift}}$ & Lift-rotor advance ratio & 2.95 \\
    $J_{\mathrm{prop}}$ & Tractor-propeller advance ratio & 0.93 \\
    $N_{\mathrm{w}}$ & Discrete wake nodes & 24 \\
    $N_{\mathrm{r}}$ & MRF-VLM wake iterations & 25 \\
    $W_{\mathrm{LF}}$ & MRF-VLM averaging window & Last 5 iter. \\
    $N_{\mathrm{rev}}$ & UVLM simulated rotor revolutions & 4 \\
    $W_{\mathrm{HF}}$ & UVLM averaging window & Final rev. \\
    \bottomrule
  \end{tabularx}
\end{table}

Across the lifting surfaces, fuselage and three-bladed rotors, the reference
computational mesh comprises 4,820 surface elements. In online MRF-VLM
evaluations~\cite{du2025vspaero}, $N_{\mathrm{w}}$ controls spatial wake
discretization and $N_{\mathrm{r}}$ sets the number of quasi-steady
wake-relaxation iterations. In UVLM evaluations, the rotor blades and free wake
advance over $N_{\mathrm{rev}}=4$ revolutions of the tractor-propeller period
$T_{\mathrm{rev}}=1/n_p$ using adaptive azimuthal time-stepping
($\Delta\psi_p\approx\SI{16}{\degree}\text{--}\SI{18}{\degree}$, 20--22 steps
per revolution) at the same spatial wake resolution. Component mesh counts and
discretization convergence checks are reported in \cref{tab:b1-mrf,tab:c1-uvlm}. At
both fidelity levels, averaged lift and total drag coefficients over the
averaging window $W_m$ in \cref{tab:solver-settings} are computed as
\begin{equation}
  \overline{C}_{F}^{m}(\boldsymbol{x})
  = \frac{1}{|W_m|}\sum_{s\in W_m} C_{F,s}^{m}(\boldsymbol{x}),
  \qquad F\in\{L,D\},\; m\in\{\mathrm{LF},\mathrm{HF}\},
  \label{eq:window-avg}
\end{equation}
where $W_{\mathrm{LF}}$ spans the final five MRF-VLM iterations after stability
screening and $W_{\mathrm{HF}}$ spans the final UVLM revolution
($t/T_{\mathrm{rev}}\in[3,\,4]$) after start-up transients decay. Substituting
these averages into \cref{eq:valid-reward} gives $r_{\mathrm{LF}}$ and
$r_{\mathrm{HF}}$.

\subsection{Pretraining dataset, training hyperparameters and computing environment}
\label{sec:pretraining-data}

Latin hypercube sampling~\cite{mckay1979lhs} across the 72-dimensional design
space (\cref{tab:design-variables}) generated 40,000 initial samples. Following OpenVSP geometry generation and
MRF-VLM stability screening, 31,259 valid configurations were retained as the
offline dataset $\mathcal{D}_0$ and partitioned into 28,134 training samples
($\mathcal{D}_{\mathrm{train}}\subset\mathcal{D}_0$) and 3,125 validation samples.
Configurations generated during online learning are kept separate from this
validation split. Default pretraining uses the 4-block Transformer backbone
($d_{\mathrm{model}}=256$, $h=8$, 3.81\,M parameters) trained for 33,000 AdamW
steps at batch size 512 with a $2\times 10^{-4}$ peak learning rate, 500-step
linear warmup and validation-plateau decay. Sampling uses exponential
moving-average (EMA) weights (decay 0.999) and 20 Euler ODE steps.

One aerodynamic evaluation is defined as one independent VSPAERO run launched
for a single candidate configuration at a given design point, counted
regardless of solver convergence or parallel execution. Online reinforcement
learning runs for $K=12$ rounds of $M=100$ candidate evaluations per round.
Bounded-AWR sets $q=0.25$, $Q_{99}$ clipping, $\tau=8.0$ and $w_{\max}=20.0$,
followed by $T_{\mathrm{upd}}=200$ AdamW steps per round at mini-batch size 64,
learning rate $10^{-4}$ and gradient-norm clip 5.0. Batch aerodynamic calculations were executed
in parallel on compute nodes equipped with dual Intel Xeon Gold 6258R processors
(56 physical cores and \SI{187}{\gibi\byte} RAM per node), while neural-network
training ran on a single NVIDIA GeForce RTX 5080 GPU. On the same compute nodes, one MRF-VLM run averages 0.36 core-hours versus 23.2
core-hours for time-accurate UVLM, a 65-fold difference in computational cost.
Running 1,200 online evaluations with UVLM would consume roughly 28,000
core-hours per training run, motivating low-fidelity online training paired with
unsteady UVLM evaluation.
\section{Results and discussion}
\label{sec:results}

\subsection{Flow-matching prior pretraining and ablation analysis}
\label{sec:results-pretraining}

\subsubsection{Design-space correlations and velocity-backbone comparison}
\label{sec:results-backbones}

\begin{figure*}[t]
  \centering
  \manuscriptfigure{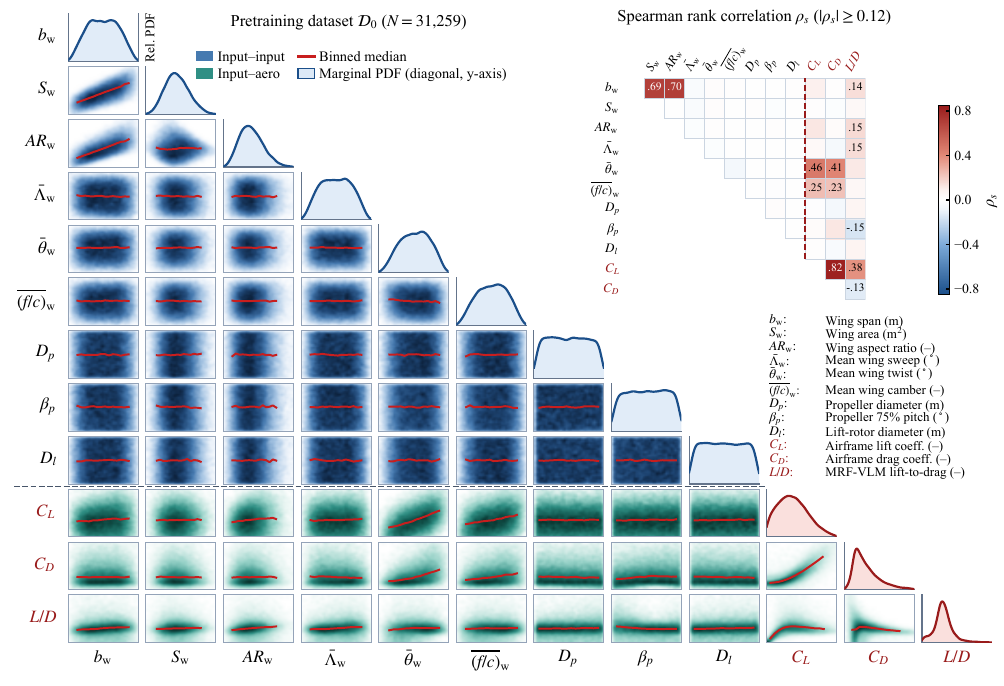}{116mm}
  \caption{Joint pairwise densities, diagonal marginal PDFs
  (vertical axis: relative density) and Spearman rank correlations in
  $\mathcal{D}_0$ ($|\mathcal{D}_0|=31{,}259$).}
  \label{fig:design-pairplot}
\end{figure*}

Offline pretraining aims to capture the joint geometric distribution of
feasible configurations across the 72-dimensional design space without
memorizing training samples.
\Cref{fig:design-pairplot} summarizes the joint pairwise distributions and
Spearman rank correlations across representative geometric parameters and
airframe aerodynamic responses over the 31,259 validated MRF-VLM
configurations of the pretraining dataset $\mathcal{D}_0$. Wing span
$b_{\mathrm{w}}$ couples strongly with planform area $S_{\mathrm{w}}$
($\rho_s=+0.69$) and aspect ratio $AR_{\mathrm{w}}$ ($\rho_s=+0.70$). Mean
wing twist $\bar{\theta}_{\mathrm{w}}$ ($\rho_s=+0.46$) and mean camber $\overline{(f/c)}_{\mathrm{w}}$
($\rho_s=+0.25$) correlate most strongly with $C_L$, which in turn couples
tightly with $C_D$ along the drag polar ($\rho_s=+0.82$). By contrast, every
individual variable shows weak marginal rank correlation with $L/D$
($|\rho_s|\le 0.15$), indicating that high aerodynamic efficiency requires
coordinated multi-component geometry rather than single-parameter adjustments.

Given
generated samples $\mathcal{S}_{\mathrm{gen}}=\{\hat{\boldsymbol{x}}_i\}_{i=1}^{N_{\mathrm{gen}}}$
and a fixed validation subset $\mathcal{S}_{\mathrm{val}}=\{\boldsymbol{y}_j\}_{j=1}^{N_{\mathrm{val}}}$
($N_{\mathrm{gen}}=N_{\mathrm{val}}=1{,}000$) in normalized design space,
pretraining distribution matching is assessed alongside validation flow-matching
loss by three complementary metrics. Using the Gaussian kernel
$k_{\sigma}(\boldsymbol{u},\boldsymbol{v})=\exp(-\lVert\boldsymbol{u}-\boldsymbol{v}\rVert_2^2/(2\sigma^2))$
with reference median pairwise distance $\sigma_0$ on $\mathcal{S}_{\mathrm{val}}$
and bandwidth multiples $\mathcal{S}_{\sigma}=\{0.5,1.0,2.0\}$, the multi-scale
maximum mean discrepancy (MMD)~\cite{gretton2012kernel} is defined as
\begin{equation}
  \begin{aligned}
    \operatorname{MMD}_{\sigma}^{2}
    &= \frac{1}{N_{\mathrm{gen}}^{2}}\sum_{i,i'=1}^{N_{\mathrm{gen}}}k_{\sigma}(\hat{\boldsymbol{x}}_i,\hat{\boldsymbol{x}}_{i'})
    + \frac{1}{N_{\mathrm{val}}^{2}}\sum_{j,j'=1}^{N_{\mathrm{val}}}k_{\sigma}(\boldsymbol{y}_j,\boldsymbol{y}_{j'})\\
    &\quad - \frac{2}{N_{\mathrm{gen}}N_{\mathrm{val}}}\sum_{i=1}^{N_{\mathrm{gen}}}\sum_{j=1}^{N_{\mathrm{val}}}k_{\sigma}(\hat{\boldsymbol{x}}_i,\boldsymbol{y}_j),\\
    \operatorname{MMD}_{\mathrm{ms}}
    &= \frac{1}{|\mathcal{S}_{\sigma}|}\sum_{\gamma\in\mathcal{S}_{\sigma}}
    \operatorname{MMD}_{\gamma\sigma_0}.
  \end{aligned}
  \label{eq:mmd-ms}
\end{equation}
Marginal coordinate alignment across all $d=72$ variables is measured by the
mean two-sample Kolmogorov--Smirnov (KS) statistic:
\begin{equation}
  \overline{\mathrm{KS}}
  = \frac{1}{d}\sum_{j=1}^{d}\sup_{u\in\mathbb{R}}
  \left|\hat{F}_{\mathrm{gen},j}(u)-\hat{F}_{\mathrm{val},j}(u)\right|,
  \label{eq:mean-ks}
\end{equation}
where $\hat{F}_{\mathrm{gen},j}$ and $\hat{F}_{\mathrm{val},j}$ denote the
$j$th-coordinate empirical cumulative distribution functions. Absence of
training-set memorization is verified via the median distance-to-closest-record
(DCR) ratio relative to $\mathcal{D}_{\mathrm{train}}$ (values near unity
indicate generalization without memorization), with
$d_{\min}(\boldsymbol{u},\mathcal{D}_{\mathrm{train}})=\min_{\boldsymbol{x}\in\mathcal{D}_{\mathrm{train}}}\lVert\boldsymbol{u}-\boldsymbol{x}\rVert_2$:
\begin{equation}
  \mathrm{DCR}_{\mathrm{ratio}}
  = \frac{\operatorname{median}_{\hat{\boldsymbol{x}}\in\mathcal{S}_{\mathrm{gen}}}\,d_{\min}(\hat{\boldsymbol{x}},\mathcal{D}_{\mathrm{train}})}
  {\operatorname{median}_{\boldsymbol{y}\in\mathcal{S}_{\mathrm{val}}}\,d_{\min}(\boldsymbol{y},\mathcal{D}_{\mathrm{train}})}.
  \label{eq:dcr-ratio}
\end{equation}

\begin{table*}[t]
  \centering
  \caption{Pretraining distribution-matching performance of three
  velocity-backbone families.}
  \label{tab:pretrain-backbones}
  \setlength{\tabcolsep}{0pt}
  \begin{tabular*}{\linewidth}{@{\extracolsep{\fill}}llccccc@{}}
    \toprule
    Backbone & Config. & Params (M) & Val. loss & Multi-scale MMD & Mean KS & DCR ratio \\
    \midrule
    FiLM-MLP & $d_{\mathrm{h}}=160,\,L=4$ & 1.09 & 1.5658 & 0.0330 & 0.0859 & 0.9750 \\
             & $d_{\mathrm{h}}=320,\,L=4$ & 4.24 & 1.5422 & 0.0362 & 0.0525 & 0.9630 \\
             & $d_{\mathrm{h}}=512,\,L=4$ & 10.71 & 1.5565 & 0.0375 & 0.0512 & 0.9585 \\
    \midrule
    1D-ResNet & $C=160,\,L=4$ & 0.92 & 1.5131 & 0.0322 & 0.0432 & 0.9771 \\
              & $C=320,\,L=4$ & 3.35 & 1.5131 & 0.0319 & 0.0429 & 0.9775 \\
              & $C=512,\,L=6$ & 12.31 & 1.5130 & 0.0321 & 0.0430 & 0.9768 \\
    \midrule
    Transformer & $d_{\mathrm{model}}=128,\,L=4,\,h=4$ & 0.97 & 1.5139 & 0.0321 & 0.0434 & 0.9769 \\
                & $d_{\mathrm{model}}=256,\,L=4,\,h=8^{\star}$ & 3.81 & 1.5136 & 0.0314 & 0.0426 & 0.9785 \\
                & $d_{\mathrm{model}}=384,\,L=6,\,h=8$ & 12.65 & 1.5135 & 0.0308 & 0.0420 & 0.9799 \\
    \bottomrule
  \end{tabular*}
  \tablenote{$^{\star}$Default velocity backbone adopted in this study.}
\end{table*}

\Cref{tab:pretrain-backbones} compares three velocity-backbone families
(FiLM-MLP, 1D-ResNet with kernel size 3 and Transformer) at parameter counts of approximately
1\,M, 3.8\,M and 11--13\,M. Across all three scales, FiLM-MLP yields
consistently higher validation losses (1.5422--1.5658) and marginal KS statistics (0.0512--0.0859)
than the other two architectures, with multi-scale MMD degrading from 0.0330 to
0.0375 and median DCR ratio dropping from 0.9750 to 0.9585 as parameter count
increases. 1D-ResNet attains low validation losses (1.5130--1.5131), yet its global
distribution matching saturates as parameter count scales from 0.92\,M to
12.31\,M: multi-scale MMD remains within 0.0319--0.0322 and mean KS within
0.0429--0.0432, reflecting the limited receptive field of local convolutions for
cross-component couplings. By contrast, the Transformer improves distribution
matching monotonically with scale, lowering multi-scale MMD from 0.0321 to
0.0308 and mean KS from 0.0434 to 0.0420 while raising median DCR ratio from
0.9769 to 0.9799. Expanding the Transformer from 3.81\,M
($d_{\mathrm{model}}=256,\,L=4,\,h=8$) to 12.65\,M parameters multiplies model
size by 3.3 for only a 0.0001 reduction in validation loss and a 0.0006 gain in
MMD and mean KS. Balancing distribution fidelity against online ODE sampling and
update cost, the 3.81\,M Transformer is adopted as the default backbone.

\begin{table*}[t]
  \centering
  \caption{Combinatorial ablation comparison of offline prior-construction
  mechanisms ($2^3$ settings).}
  \label{tab:pretrain-factorial}
  \begin{tabularx}{\linewidth}{@{}l *{3}{M{0.94}} M{1.16} *{2}{M{0.98}} *{2}{M{1.03}}@{}}
    \toprule
    & \multicolumn{3}{c}{Offline mechanism} & \multicolumn{3}{c}{Distribution matching} & \multicolumn{2}{c}{Surrogate pred. $L/D$} \\
    \cmidrule(lr){2-4}\cmidrule(lr){5-7}\cmidrule(l){8-9}
    Setting & \shortstack{Top-20\%\\trunc.} & \shortstack{Exp.\\weight} & \shortstack{Cond.\\input} & \shortstack{Multi-scale\\MMD} & \shortstack{Mean\\KS} & \shortstack{DCR\\ratio} & Median & \shortstack{90th\\pct.} \\
    \midrule
    Base prior$^{\star}$ & --- & --- & --- & 0.0314 & 0.0426 & 0.9785 & 23.58 & 30.96 \\
    \midrule
    Single-factor & \checkmark & --- & --- & 0.0536 & 0.0562 & 0.9769 & 27.48 & 36.00 \\
                  & --- & \checkmark & --- & 0.0475 & 0.0529 & 0.9773 & 26.70 & 35.87 \\
                  & --- & --- & \checkmark & 0.0317 & 0.0427 & 0.9787 & 26.45 & 33.41 \\
    \midrule
    Two-factor & \checkmark & \checkmark & --- & 0.0609 & 0.0595 & 0.9788 & 28.43 & 38.03 \\
               & \checkmark & --- & \checkmark & 0.0693 & 0.0696 & 0.9759 & 25.79 & 33.92 \\
               & --- & \checkmark & \checkmark & 0.0312 & 0.0422 & 0.9791 & 26.94 & 35.11 \\
    \midrule
    Three-factor & \checkmark & \checkmark & \checkmark & 0.0450 & 0.0538 & 0.9776 & 25.99 & 33.68 \\
    \bottomrule
  \end{tabularx}
  \tablenote{$^{\star}$Unconditional base prior adopted in this study; \checkmark\ and --- denote enabled and disabled mechanisms, respectively.}
\end{table*}

\subsubsection{Combinatorial ablation of offline prior mechanisms}
\label{sec:results-factorial}

\Cref{tab:pretrain-factorial} reports the $2^3=8$ combinatorial ablation study on
offline prior-construction mechanisms: top-20\% performance truncation,
exponential performance weighting and cruise/target conditioning. A separate 72-dimensional surrogate model (validation Spearman rank correlation
of 0.625), trained on within-condition standardized MRF-VLM lift-to-drag labels
clipped at the 99th percentile ($Q_{99}=76.28$), is additionally used to compare
relative lift-to-drag trends across the offline prior-ablation variants. Distribution matching is evaluated on the validation-set operating conditions
(for conditional variants), whereas surrogate-predicted $L/D$ is evaluated at
the cruise design point. Comparing the unbiased base prior
against the biased variants reveals two consistent trade-offs. First,
unconditional offline filtering and reweighting raise surrogate-predicted $L/D$
only moderately within the static dataset, lifting the median from 23.58 to
27.48 under truncation, 26.70 under exponential weighting and 28.43 under both
(90th percentile 38.03). These gains come at the cost of degraded coverage, with
multi-scale MMD rising from 0.0314 to 0.0475--0.0609 and mean KS rising from
0.0426 to 0.0529--0.0595. Second, because the target cruise design point
($J_{\mathrm{prop}}=0.93$, $V_{\infty}=\SI{50}{\metre\per\second}$) lies outside
the sampled propeller advance-ratio domain ($J_{\mathrm{prop}}\in[1.0,\,1.5]$)
of $\mathcal{D}_0$, conditioning on cruise state and target performance does not
consistently outperform unconditional biasing. Exponential weighting plus
conditioning preserves low global MMD (0.0312) and slightly exceeds
unconditional weighting in predicted median (26.94 versus 26.70), whereas
combining conditioning with truncation produces a strong negative interaction
(MMD 0.0693, mean KS 0.0696 and median 25.79). Across all conditioned settings,
90th-percentile predictions (33.68--35.11) remain below those of unconditional
truncation or weighting (35.87--38.03), and medians stay below truncation-based
unconditional variants (27.48--28.43). An unconditional, unbiased base prior is therefore adopted to represent the
feasible design space, leaving cruise performance optimization to online
aerodynamic learning.

\subsection{Online reinforcement-learning comparison at cruise}
\label{sec:results-online}

\subsubsection{Multi-round training performance across update methods}
\label{sec:results-online-methods}

For online reinforcement learning, all methods start from the same unconditional
pretrained prior $p_{\theta_0}$ and share an identical MRF-VLM evaluation budget
(12 rounds of 100 candidates) and per-round optimization budget (200 gradient
steps) at the cruise design point. Five representative online flow-matching
update methods are compared against Bounded-AWR. The unweighted
update (Unweighted) applies the same top-25\% candidate
selection with uniform flow-matching regression weights~\cite{lipman2023flow}. Group relative policy optimization
(GRPO)~\cite{flowgrpo2025} organizes the 100 candidates per round into 20
groups of five stochastic Euler rollouts sharing initial noise vectors and
updates the model via within-group standardized advantages, proximal policy
clipping and an analytic KL penalty (coefficient 0.02) relative to
$p_{\theta_0}$. Direct preference optimization (DPO)~\cite{wallace2024dpo} forms
a pairwise preference loss over strictly ordered valid candidates from
flow-matching reconstruction errors, regularized by the velocity-drift
mean-squared error relative to the round-start model. Reward-conditioned
policies (RCP)~\cite{kumar2019rcp} add a zero-initialized residual conditioning
branch trained on within-round standardized lift-to-drag ratios and sample at the
90th-percentile valid reward of the preceding round. Surrogate-gradient refinement
(SGR) adapts differentiable surrogate-gradient flow
guidance~\cite{dflowsur2025}: it freezes the pretrained velocity backbone, fits
a Gaussian kernel ridge regression model to the current round's valid designs,
and trains a terminal residual network along the surrogate gradient. Online training progress is tracked via first- and final-round median MRF-VLM
lift-to-drag ratios among valid designs, high-$L/D$
yield (the fraction of all scheduled evaluations yielding valid solutions with
$r_{\mathrm{LF}}\ge 100$), and final-round valid-solution rate.

\begin{figure}[!tb]
  \centering
  \manuscriptfigure{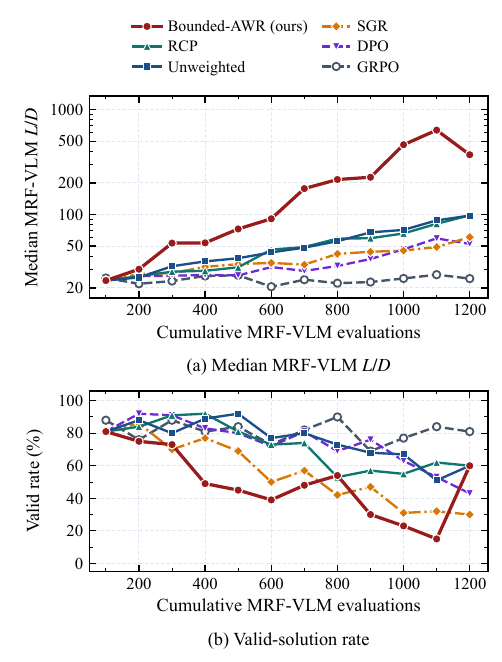}{112mm}
  \caption{Online training trajectories of six flow-matching update methods
  versus cumulative MRF-VLM evaluations: (a) median MRF-VLM $L/D$; (b)
  valid-solution rate.}
  \label{fig:training-curves}
\end{figure}

The resulting metrics across the six online update methods are reported in \cref{tab:online-mrf}, and round-by-round trajectories are
shown in \cref{fig:training-curves}a,b. Initialized from the same
unconditional prior, all six methods start from nearly identical first-round
median MRF-VLM lift-to-drag ratios between 23.49 and 24.85.

\begin{table*}[t]
  \centering
  \caption{Online training performance of six flow-matching update methods at
  cruise.}
  \label{tab:online-mrf}
  \begin{tabularx}{\linewidth}{@{}l *{4}{M{0.95}} M{1.20}@{}}
    \toprule
    & \multicolumn{2}{c}{Median MRF-VLM $L/D$} & \multicolumn{2}{c}{High-$L/D$ yield ($r_{\mathrm{LF}}\ge 100$, \%)} & \\
    \cmidrule(lr){2-3}\cmidrule(lr){4-5}
    Method & Round 1 & Round 12 & Round 12 & Overall & R12 valid rate (\%) \\
    \midrule
    Unweighted & 23.51 & 97.78 & 25.0 & 9.0 & 60.0 \\
    GRPO~\cite{flowgrpo2025} & 24.85 & 24.56 & 2.0 & 0.8 & 81.0 \\
    DPO~\cite{wallace2024dpo} & 23.49 & 52.56 & 10.0 & 3.6 & 43.0 \\
    RCP~\cite{kumar2019rcp} & 23.49 & 98.29 & 29.0 & 7.6 & 60.0 \\
    SGR~\cite{dflowsur2025} & 23.49 & 61.00 & 9.0 & 4.0 & 30.0 \\
    \midrule
    Bounded-AWR (ours) & 23.51 & 371.48 & 60.0 & 22.8 & 60.0 \\
    \bottomrule
  \end{tabularx}
  \tablenote{Equal MRF-VLM budget of 12 rounds $\times$ 100 configurations (Unweighted: unweighted update; GRPO: group relative policy optimization; DPO: pairwise preference training; RCP: reward-conditioned generation; SGR: surrogate-gradient refinement; Bounded-AWR: bounded advantage-weighted update). Yield and valid-rate percentages are normalized by all scheduled evaluations.}
\end{table*}

Over 12 online rounds, the six update schemes diverge substantially. Constrained
by likelihood-ratio clipping over 72-dimensional stochastic paths and the KL
penalty, GRPO remains near the initial prior with a final-round median $L/D$ of
24.56 while retaining the highest final-round valid rate (81.0\%), yet yields
only 0.8\% of candidates with $r_{\mathrm{LF}}\ge 100$ over the 1,200-evaluation
budget. Pairwise preference training (DPO) and surrogate-gradient refinement (SGR) raise
the final-round median to 52.56 and 61.00, respectively. However, sparse
preference-pair noise and local kernel-ridge extrapolation errors lower their
final-round valid rates to 43.0\% and 30.0\%, limiting overall
$r_{\mathrm{LF}}\ge 100$ yields to 3.6\% and 4.0\%. The unweighted update
(Unweighted) and reward-conditioned generation (RCP) reach final-round medians
of 97.78 and 98.29 at a 60.0\% valid rate, with overall high-$L/D$ yields of
9.0\% and 7.6\%. Combining bounded exponential advantage weights with top-25\%
selection concentrates probability mass much more strongly toward high-reward
configurations. Bounded-AWR reaches a final-round MRF-VLM median of 371.48 at a
60.0\% valid rate, recovering from a transient Round-11 dip to 15.0\% near peak
MRF-VLM $L/D$. It also achieves the highest yield of $r_{\mathrm{LF}}\ge 100$ configurations,
reaching 60.0\% in Round 12 and 22.8\% across all 1,200 evaluations (274
configurations, more than 2.5 times that of any competing method). Moreover, 99.3\% of all 1,200 Bounded-AWR candidates pass OpenVSP
geometric interference checks (100.0\% in Round 12), showing that intermediate
rejections stem primarily from wake-relaxation stability screening near high-$L/D$
boundaries rather than geometric breakdown.

The final-round MRF-VLM median lift-to-drag ratio of 371.48 in
\cref{tab:online-mrf} far exceeds physically realistic cruise values, reflecting
strong exploitation of the quasi-steady potential-flow wake-relaxation
approximation. In the present multifidelity formulation, however, the design
objective is higher-fidelity unsteady aerodynamic performance rather than the
numerical output of the low-fidelity solver itself, which serves solely as an
inexpensive directional selection signal during online learning. From an ordinal
optimization standpoint, such low-fidelity overprediction continues to guide the
generative model toward higher-performing unsteady configurations whenever
cross-fidelity pairwise rank agreement over the active search region exceeds
random ordering ($\rho_{\mathrm{rank}}>50\%$). Whether this large distribution
shift translates into verified unsteady gains under time-accurate UVLM, and
where low-fidelity rank guidance reaches its reliability boundary, are examined
in \cref{sec:results-uvlm,sec:results-ranking}.

\begin{figure}[!t]
  \centering
  \manuscriptfigure{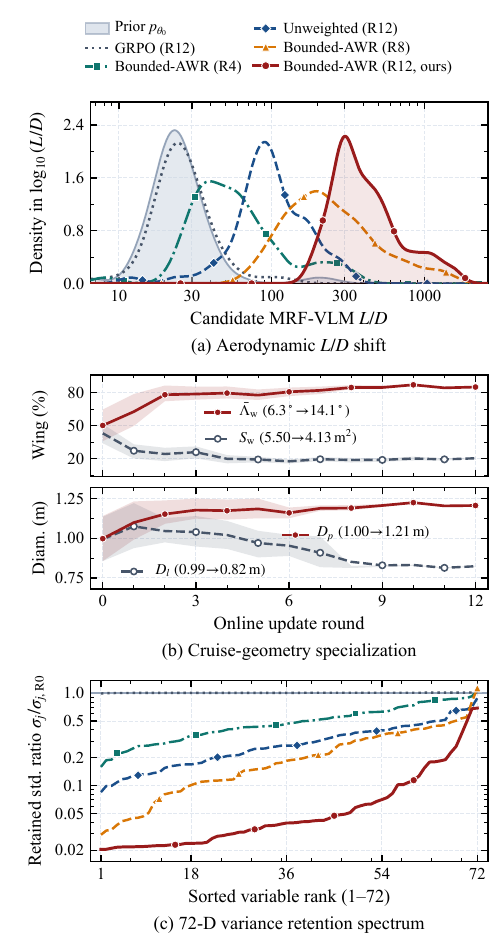}{160mm}
  \caption{Evolution of aerodynamic performance distribution, cruise-geometry
  parameters and 72-dimensional variance retention across online rounds.}
  \label{fig:distribution-shift}
\end{figure}

\subsubsection{Design-distribution evolution and single-round mechanism ablations}
\label{sec:results-online-mechanisms}

To examine how online updates reshape both aerodynamic performance and the
underlying 72-dimensional design distribution, \cref{fig:distribution-shift}
analyzes the round-by-round candidate distributions alongside 4,000
configurations sampled per checkpoint from R0 to R12. In aerodynamic performance
space (\cref{fig:distribution-shift}a), GRPO remains near the initial prior and
the unweighted update saturates near a median lift-to-drag ratio of 97.78,
whereas Bounded-AWR shifts the candidate distribution progressively toward
higher $L/D$ across rounds R4, R8 and R12. \Cref{fig:distribution-shift}b plots the corresponding geometric mean
trajectories and interquartile bands, with $\bar{\Lambda}_{\mathrm{w}}$ and
$S_{\mathrm{w}}$ scaled as percentages of their inboard/mid-wing sweep
$[-\SI{5}{\degree},\,\SI{17.5}{\degree}]$ and planform-area
$[2.90,\,8.96]\,\si{\metre\squared}$ ranges. Across 4,000 generated
configurations per checkpoint, mean wing sweep $\bar{\Lambda}_{\mathrm{w}}$
rises monotonically from \SI{6.3}{\degree} to \SI{14.1}{\degree} while mean
main-wing area $S_{\mathrm{w}}$ contracts from \SI{5.50}{\metre\squared} to
\SI{4.13}{\metre\squared}. Over the same rounds, mean tractor-propeller diameter
$D_p$ expands from \SI{1.00}{\metre} to \SI{1.21}{\metre} and lift-rotor
diameter $D_l$ decreases from \SI{0.99}{\metre} to \SI{0.82}{\metre}. In
\cref{fig:distribution-shift}c, the sorted 72-dimensional standard-deviation
spectrum confirms that the final generative model does not collapse to a point
solution. GRPO leaves all 72 marginal spreads nearly
unchanged ($\sigma_j / \sigma_{j,\mathrm{R0}} \approx 1.01$), and unweighted
updates contract primary variables only moderately ($\ge 0.085$). By contrast,
Bounded-AWR tightens approximately 45 cruise-governing parameters
($\sigma_j / \sigma_{j,\mathrm{R0}} \in [0.020,\,0.050]$) while retaining
15\%--69\% of the prior standard deviation across secondary geometric degrees of
freedom.

In single-round replay ablations from a shared parameter vector
$\boldsymbol{\theta}_{\mathrm{start}}$, each ablated update yields a parameter
increment $\Delta\boldsymbol{\theta}=\boldsymbol{\theta}_{\mathrm{end}}-\boldsymbol{\theta}_{\mathrm{start}}$
and normalized designs $\{\hat{\boldsymbol{x}}_j\}_{j=1}^{N_{\mathrm{eval}}}$ on
$N_{\mathrm{eval}}=16$ fixed Gaussian noise vectors. Alignment with the
reference Bounded-AWR update ($\Delta\boldsymbol{\theta}_{\mathrm{ref}}$,
$\{\hat{\boldsymbol{x}}_{j,\mathrm{ref}}\}_{j=1}^{N_{\mathrm{eval}}}$) is measured by
update cosine similarity and normalized design root-mean-square error:
\begin{equation}
  \begin{aligned}
    \operatorname{Cos}(\Delta\boldsymbol{\theta},\Delta\boldsymbol{\theta}_{\mathrm{ref}})
    &= \frac{\langle\Delta\boldsymbol{\theta},\,\Delta\boldsymbol{\theta}_{\mathrm{ref}}\rangle}
    {\lVert\Delta\boldsymbol{\theta}\rVert_2\,\lVert\Delta\boldsymbol{\theta}_{\mathrm{ref}}\rVert_2},\\
    \operatorname{RMSE}_{\mathrm{des}}
    &= \sqrt{\frac{1}{N_{\mathrm{eval}}\,d}\sum_{j=1}^{N_{\mathrm{eval}}}
    \left\lVert\hat{\boldsymbol{x}}_j-\hat{\boldsymbol{x}}_{j,\mathrm{ref}}\right\rVert_2^2}.
  \end{aligned}
  \label{eq:replay-metrics}
\end{equation}

\begin{table}[!tb]
  \centering
  \caption{Single-round replay ablations on candidate selection and advantage
  weighting.}
  \label{tab:update-ablation}
  \begin{tabularx}{\linewidth}{@{}lYccc@{}}
    \toprule
    Subset & Weighting & ESS & Cos. & RMSE \\
    \midrule
    Top 25\% & Bounded adv.$^{\star}$ & 5.48 & 1.000 & 0.000 \\
    \midrule
    All valid & Uniform & 52.61 & 0.468 & 0.246 \\
    All valid & Bounded adv. & 19.61 & 0.531 & 0.207 \\
    Rand. 25\% & Uniform & 13.58 & 0.428 & 0.268 \\
    \midrule
    Top 25\% & Uniform & 13.58 & 0.664 & 0.196 \\
    Top 25\% & Permuted adv. & 5.48 & 0.543 & 0.257 \\
    Top 25\% & Rank (eq. ESS) & 5.48 & 0.887 & 0.109 \\
    Top 25\% & Uncapped adv. & 1.60 & 0.463 & 0.441 \\
    \bottomrule
  \end{tabularx}
  \tablenote{$^{\star}$Reference full Bounded-AWR update; Cos.\ and RMSE denote parameter-update cosine similarity and 72-dimensional normalized design RMSE over 16 fixed noise vectors.}
\end{table}

\begin{figure}[t]
  \centering
  \manuscriptfigure{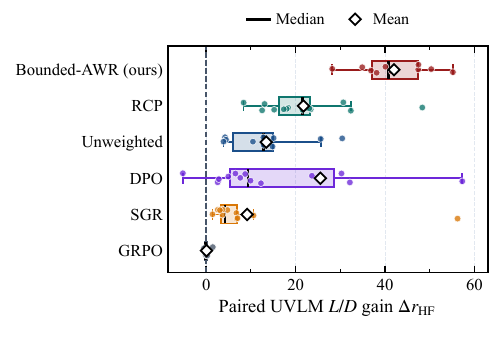}{58mm}
  \caption{Matched-noise paired UVLM lift-to-drag gains across the six online
  update methods on the held-out test set.}
  \label{fig:uvlm-comparison}
\end{figure}

\begin{figure*}[t]
  \centering
  \manuscriptfigure{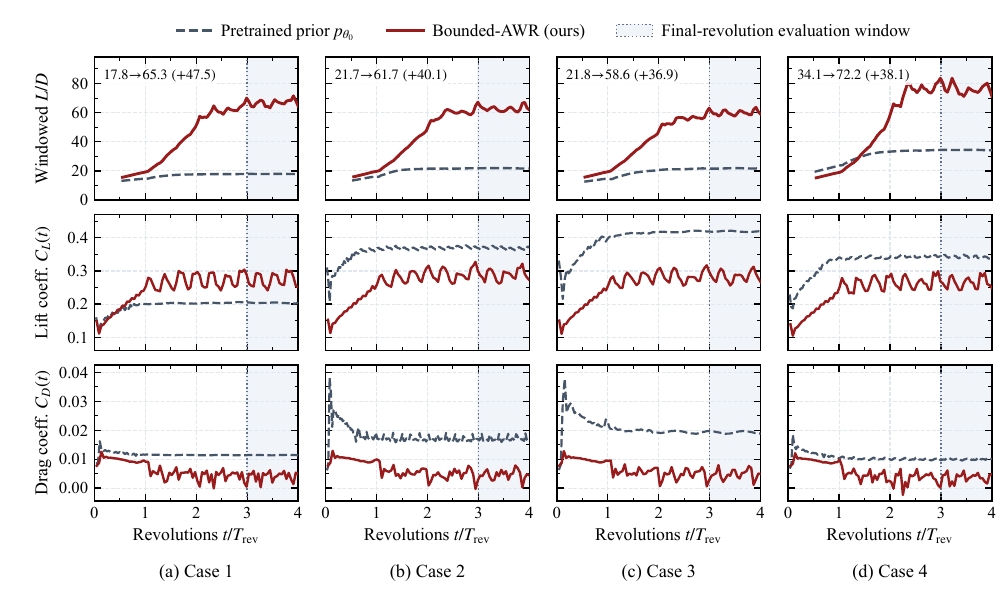}{102mm}
  \caption{Four-revolution UVLM aerodynamic time histories for four
  representative matched-noise configuration pairs (Cases 1--4).}
  \label{fig:uvlm-histories}
\end{figure*}

To isolate the respective roles of upper-quantile selection, advantage
weighting and the upper weight bound within a single update,
\cref{tab:update-ablation} reports controlled 200-step replay ablations across
all 36 historical candidate sets (3 independent runs $\times$ 12 rounds) using
the metrics in \cref{eq:ess,eq:replay-metrics}. Under
uniform weights, updating on the top-25\% high-reward subset yields a
substantially higher parameter-update cosine similarity with the full method
(0.664) than updating on all valid candidates (0.468) or a random 25\% subset
(0.428), confirming that upper-quantile filtering provides the primary update
direction. At fixed effective sample size ($\mathrm{ESS}=5.48$), randomly permuting
advantage weights within the top-25\% subset drops the update cosine to 0.543
and raises design RMSE to 0.257. ESS-matched rank weights recover 0.887 cosine
similarity with a 0.109 design RMSE, confirming that numerical advantage gaps
affect weighted updates beyond rank order alone (\cref{sec:introduction}).
Removing the upper weight bound ($w_{\max}=20$) collapses mean ESS from 5.48 to
1.60 and pulls the update toward a single extreme candidate (cosine 0.463,
design RMSE 0.441), confirming that explicit weight bounding is necessary.

\subsection{Unsteady aerodynamic performance evaluation with UVLM}
\label{sec:results-uvlm}

\subsubsection{Held-out unsteady performance comparison}
\label{sec:results-uvlm-summary}

The pretrained prior and the six online-updated final models are evaluated at
the cruise design point with time-accurate UVLM on $N_{\mathrm{eval}}=16$
held-out Gaussian noise vectors. Unsteady aerodynamic performance is quantified via mean unsteady $L/D$, paired gain
$\overline{\Delta r}_{\mathrm{HF}}$ (\cref{eq:paired-gain}), valid-solution rate
and the fraction of valid designs exceeding the 75th-percentile threshold
$Q_{75}$ of the pretrained prior (both rates normalized by all 16 scheduled
samples). \Cref{tab:uvlm-eval} summarizes the resulting
unsteady metrics, and \cref{fig:uvlm-comparison} compares the paired
lift-to-drag gains across the six online methods.

\begin{table}[!tb]
  \centering
  \caption{Time-accurate UVLM aerodynamic performance on held-out test samples
  ($N_{\mathrm{eval}}=16$).}
  \label{tab:uvlm-eval}
  \begin{tabularx}{\linewidth}{@{}Y*{4}{c}@{}}
    \toprule
    Method & \shortstack{Mean\\$L/D$} & $\overline{\Delta r}_{\mathrm{HF}}$ & \shortstack{Valid\\(\%)} & \shortstack{$>Q_{75}$\\(\%)} \\
    \midrule
    Prior~\cite{lipman2023flow} & 22.76 & --- & 62.5 & 18.8 \\
    Unweighted & 34.40 & $+$13.45 & 100.0 & 87.5 \\
    GRPO~\cite{flowgrpo2025} & 21.30 & $+$0.05 & 75.0 & 18.8 \\
    DPO~\cite{wallace2024dpo} & 41.01 & $+$25.53 & 87.5 & 75.0 \\
    RCP~\cite{kumar2019rcp} & 39.92 & $+$21.75 & 100.0 & 100.0 \\
    SGR~\cite{dflowsur2025} & 27.83 & $+$9.15 & 81.3 & 62.5 \\
    \midrule
    Bounded-AWR (ours) & 65.25 & $+$42.00 & 100.0 & 100.0 \\
    \bottomrule
  \end{tabularx}
  \tablenote{Prior denotes the pretrained prior ($Q_{75}=27.52$); method abbreviations follow \cref{tab:online-mrf}.}
\end{table}

\begin{figure*}[t]
  \centering
  \manuscriptfigure{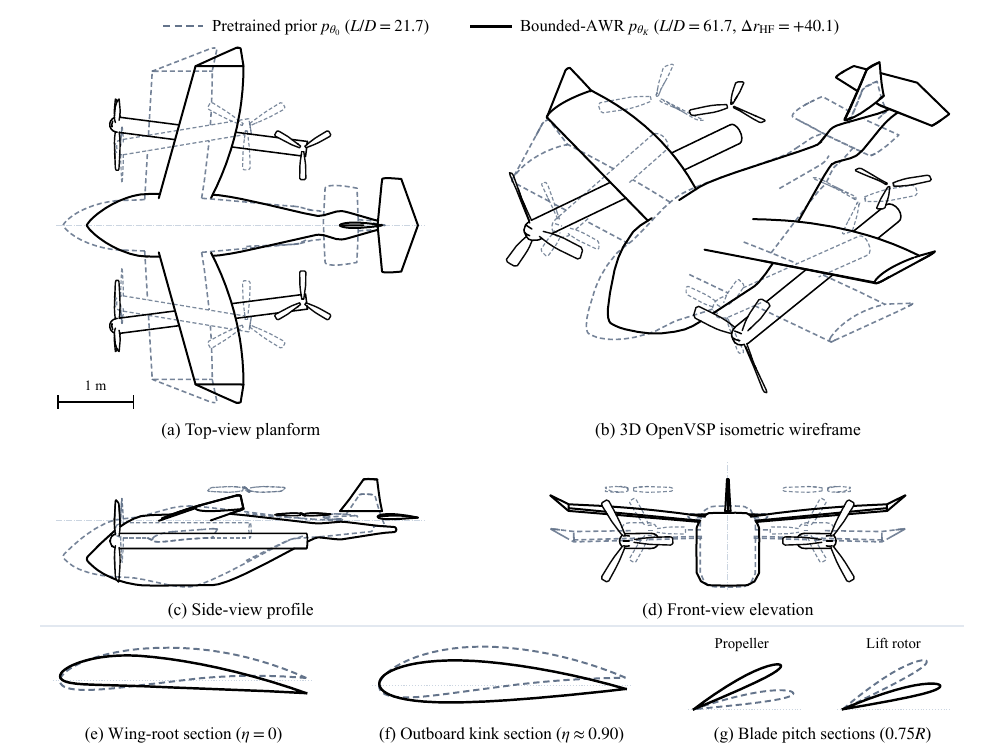}{126.5mm}
  \caption{Full-configuration OpenVSP orthographic three-view outlines,
  three-dimensional isometric view and airfoil and blade section comparisons
  between the pretrained prior $p_{\theta_0}$ (dashed) and Bounded-AWR
  $p_{\theta_K}$ (solid) for the representative paired Case 2 configurations.}
  \label{fig:planform-evolution}
\end{figure*}

Under time-accurate UVLM evaluation, Bounded-AWR achieves a mean unsteady
lift-to-drag ratio of 65.25 and a paired mean gain of $+42.00$ (paired median
$+40.79$) over the matched pretrained baseline (22.76). All 16 held-out samples yield valid UVLM solutions and exceed the prior
75th-percentile threshold $Q_{75}$. Among the competing schemes, DPO ($+25.53$, skewed above its $+9.32$
paired median by an upper-tail sample) and RCP ($+21.75$) achieve the next
largest unsteady gains, followed by Unweighted ($+13.45$) and SGR ($+9.15$),
whereas GRPO yields negligible improvement ($+0.05$). Because UVLM is a
potential-flow model that omits viscous separation, transition and full parasite
drag, the absolute $L/D$ values in \cref{tab:uvlm-eval} naturally differ from
viscous CFD or flight-test magnitudes. Taking time-accurate UVLM as the target
higher-fidelity reference, the central result is that online learning driven
solely by an approximately 65-fold cheaper, non-differentiable MRF-VLM solver
achieves substantial verified gains ($+42.00$), despite late-round low-fidelity
reward exploitation (MRF-VLM median 371.48). Whenever low- and higher-fidelity
solvers maintain sufficient cross-fidelity rank consistency over the active
search region (\cref{sec:results-ranking}), this low-cost training paradigm
extends to broader hierarchies such as potential flow to viscous CFD or
numerical simulation to experiment.

\begin{figure*}[t]
  \centering
  \manuscriptfigure{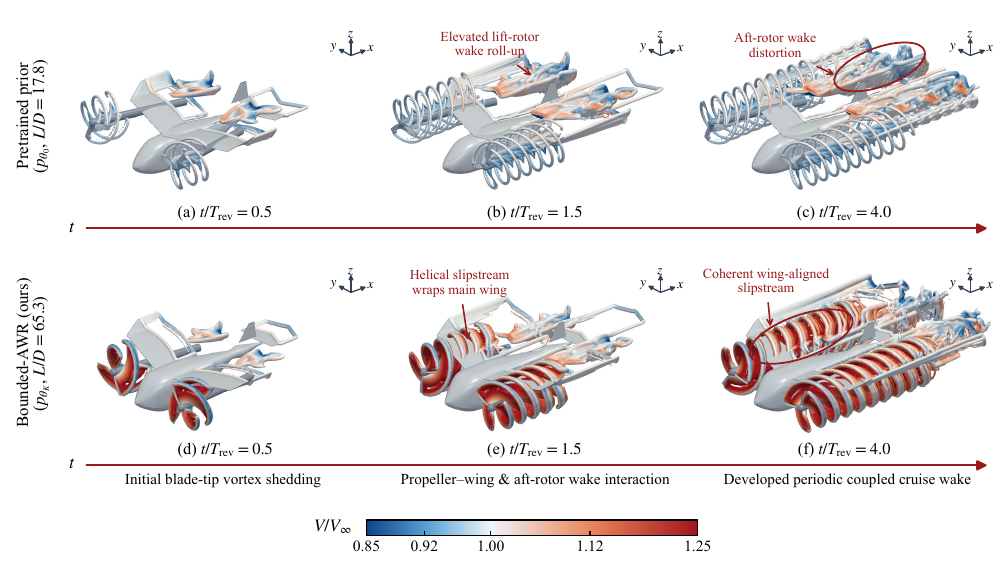}{96mm}
  \caption{Temporal evolution of three-dimensional UVLM wake-vortex isosurfaces
  colored by $V/V_\infty$ for the matched-noise Case 1 pair at cruise.}
  \label{fig:uvlm-wake-evolution}
\end{figure*}

\subsubsection{Aerodynamic performance and airframe geometry evolution}
\label{sec:results-uvlm-geometry}

\Cref{fig:uvlm-histories} compares the UVLM time histories over four propeller
revolutions for four representative matched-noise pairs (Cases 1--4). Their final-revolution
lift-to-drag ratios rise from $17.8$, $21.7$, $21.8$ and $34.1$ under the
pretrained prior to $65.3$, $61.7$, $58.6$ and $72.2$ under Bounded-AWR
(unrounded paired gains of $+36.9$ to $+47.5$). Across all four pairs, start-up
transients decay within two revolutions, and $C_L(t)$, $C_D(t)$ and the trailing
one-revolution $L/D$ settle into a quasi-steady state over
$t/T_{\mathrm{rev}}\in[3,\,4]$. This convergence validates the averaging window
$W_{\mathrm{HF}}$ in \cref{tab:solver-settings,eq:window-avg} and confirms that
the gains in \cref{tab:uvlm-eval} do not stem from transient fluctuations. Force
decomposition shows that the $L/D$ gain arises primarily from slipstream-induced
drag reduction. Once the tractor-propeller wake convects across the main wing
near $t/T_{\mathrm{rev}}\approx 1.0$, $C_D(t)$ drops from $0.009$--$0.010$ to a
cycle-averaged mean of $0.004$--$0.005$ ($60\%$--$75\%$ below the
$0.010$--$0.020$ prior baselines), while $C_L(t)$ oscillates periodically around
$0.26$--$0.30$ at the blade-passing frequency.

\begin{figure*}[t]
  \centering
  \manuscriptfigure{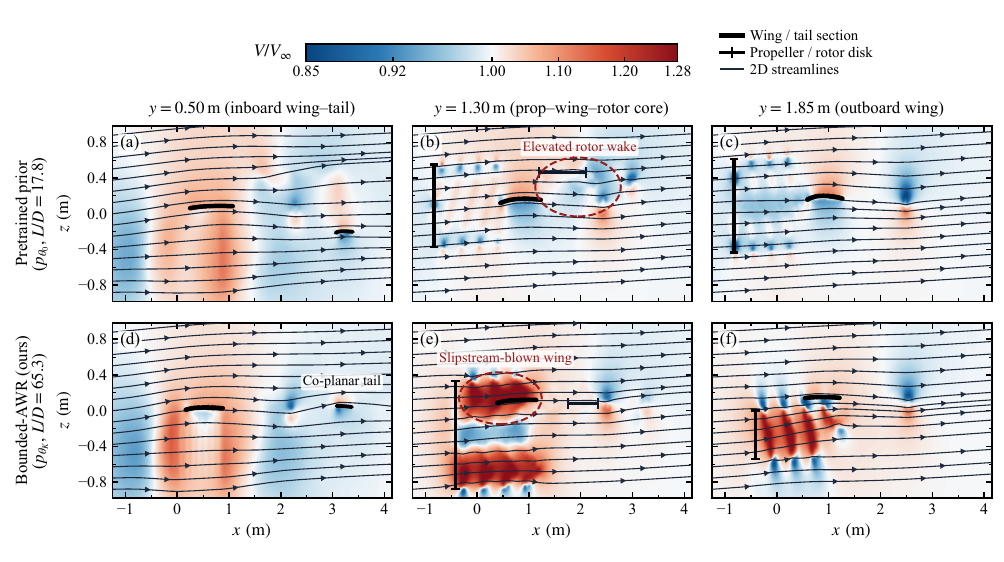}{95mm}
  \caption{Spanwise UVLM velocity-ratio ($V/V_\infty$) contours and in-plane
  streamlines for the matched-noise Case 1 pair at $t/T_{\mathrm{rev}}=4.0$.}
  \label{fig:uvlm-slices}
\end{figure*}

\Cref{fig:planform-evolution} further compares the planform outlines and airfoil
sections across Cases 1--4. Whereas the pretrained designs vary widely in aspect ratio ($AR=5.9$--$9.4$),
sweep angle, and rotor and propeller placement, all four Bounded-AWR airframes converge onto
swept main wings of moderate aspect ratio ($AR=7.3$--$7.9$). Enlarged tractor propellers align ahead of the mid-wing span, and smaller lift
rotors shift aft of the wing trailing edge. Horizontal tails move to the aft
fuselage to increase the tail moment arm and clear the near-wing downwash;
fuselage contours and secondary dimensions retain visible inter-sample variation
consistent with \cref{fig:distribution-shift}c. Across spanwise airfoil sections
(with $\eta=y/(b_{\mathrm{w}}/2)$, thickness-to-chord ratio $t/c$ and
camber-to-chord ratio $f/c$), wing-root profiles ($\eta=0$) thin from
$t/c=11.3\%$--$16.9\%$ to $10.2\%$--$10.3\%$ ($f/c=3.0\%$--$3.8\%$), whereas
outboard kink profiles ($\eta\approx 0.90$) reduce camber from
$f/c=4.0\%$--$5.7\%$ to $1.5\%$ ($t/c=13.7\%$--$14.4\%$).

\subsubsection{Flow dynamics analysis}
\label{sec:results-uvlm-flowfield}

Taking the Case 1 pair ($L/D$ increasing from $17.8$ to $65.3$) as an example,
\cref{fig:uvlm-wake-evolution,fig:uvlm-slices} present the temporal evolution
of three-dimensional wake-vortex isosurfaces and the final-revolution spanwise
sectional flow fields. Tracing the three-dimensional vortex evolution across
$t/T_{\mathrm{rev}}=0.5$, $1.5$ and $4.0$ in \cref{fig:uvlm-wake-evolution},
both configurations initially shed blade-tip helices and main-wing starting
vortex loops ($t/T_{\mathrm{rev}}=0.5$), after which their coupled wake
structures diverge. Under the pretrained prior, weakly loaded outboard
propellers shed low-speed tip spirals ($V/V_\infty \approx 0.90$--$1.05$) that
bypass the inboard wing, while elevated lift rotors shed cycloidal wakes that
impinge and roll up into distorted plumes above the downward-offset tailplane
($t/T_{\mathrm{rev}}=1.5$--$4.0$). Under Bounded-AWR, by contrast, close-coupled tractor propellers shed coherent
high-momentum slipstream wakes ($V/V_\infty$ up to $1.25$) that wrap across
the swept wing by $t/T_{\mathrm{rev}}=1.5$ and form a wing-aligned periodic wake
past the aft lift rotors and co-planar horizontal tail by
$t/T_{\mathrm{rev}}=4.0$. In the spanwise $X\text{--}Z$ velocity and streamline
slices of \cref{fig:uvlm-slices} ($t/T_{\mathrm{rev}}=4.0$), the pretrained
airframe places an oversized lift rotor above the mid-wing wake and offsets the
horizontal tail below the wing chord plane, causing strong wake distortion at
$y=\SI{1.30}{\metre}$ and $y=\SI{0.50}{\metre}$. In the Bounded-AWR airframe, an
enlarged tractor propeller ($D_p=\SI{1.21}{\metre}$) aligns with the mid-wing
span at $y=\SI{1.30}{\metre}$, augmenting main-wing circulation with local
slipstream speeds up to $V/V_\infty=1.28$. Simultaneously, a smaller lift
rotor ($D_l=\SI{0.82}{\metre}$) moves aft to $x=\SI{2.05}{\metre}$, the
horizontal tail co-aligns with the inboard wing wake at $y=\SI{0.50}{\metre}$,
and smooth flow is maintained across the thinned outboard section at
$y=\SI{1.85}{\metre}$.

\subsection{Cross-fidelity rank consistency and selection-induced performance loss}
\label{sec:results-ranking}

\begin{figure}[!tb]
  \centering
  \manuscriptfigure{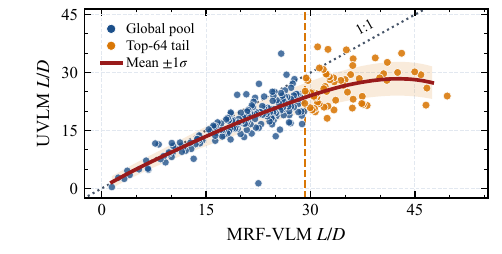}{43mm}
  \caption{Cross-fidelity lift-to-drag response between MRF-VLM and UVLM across
  254 paired configurations.}
  \label{fig:rank-response}
\end{figure}

\begin{figure}[!tb]
  \centering
  \manuscriptfigure{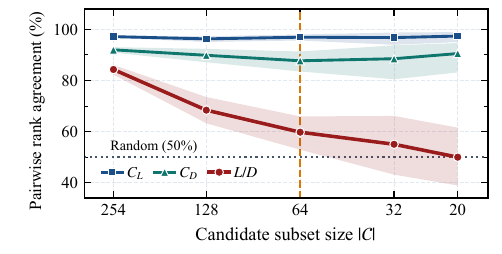}{43mm}
  \caption{Cross-fidelity pairwise rank agreement of $C_L$, $C_D$ and $L/D$
  across candidate subset sizes.}
  \label{fig:rank-agreement}
\end{figure}

\begin{figure}[!tb]
  \centering
  \manuscriptfigure{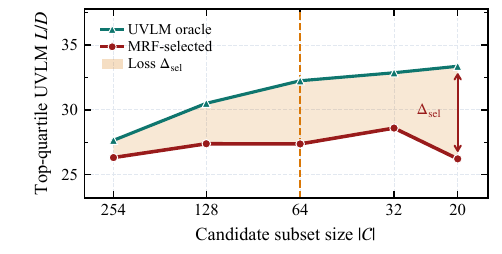}{43mm}
  \caption{Top-quartile UVLM lift-to-drag ratio and selection-induced
  performance loss across candidate subset sizes.}
  \label{fig:selection-loss}
\end{figure}

\begin{figure*}[t]
  \centering
  \manuscriptfigure{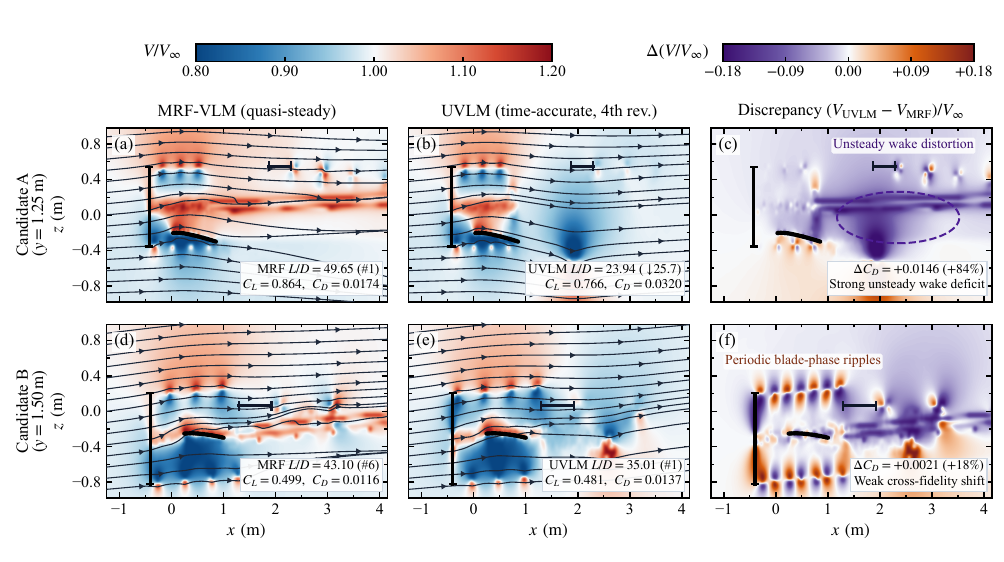}{95mm}
  \caption{Core-plane velocity fields and cross-fidelity velocity discrepancy
  between MRF-VLM and UVLM for a representative rank-inversion pair (top-20
  subset).}
  \label{fig:fidelity-flowfield}
\end{figure*}

Cross-fidelity reliability is assessed on an
independent stratified dataset of 254 valid configurations drawn across the
multi-point domain of $\mathcal{D}_0$ and evaluated at matched flight conditions
with both three-azimuth-averaged MRF-VLM and UVLM. Pairwise rank agreement $\rho_{\mathrm{rank}}$
(\cref{eq:rank-agreement}) and top-quartile selection loss $\Delta_{\mathrm{sel}}$
(\cref{eq:selection-loss}) are reported with bootstrap 95\%
confidence intervals~\cite{efron1979bootstrap} on the full set and on the top 64
and top 20 MRF-VLM subsets. To examine both the global directional validity and local breakdown of MRF-VLM
feedback, \cref{fig:rank-response,fig:rank-agreement,fig:selection-loss} report
the cross-fidelity lift-to-drag response, pairwise rank agreement and
top-quartile selection-induced performance loss across the 254-configuration
multi-point paired dataset. The results show a distinct two-regime
behavior in low-fidelity aerodynamic feedback. Across all 254 configurations (32,131 comparable pairs),
\cref{fig:rank-response,fig:rank-agreement} show a quasi-monotonic relationship
between MRF-VLM and UVLM, reaching pairwise rank agreements of 97.1\% for $C_L$,
92.0\% for $C_D$ and 84.3\% for $L/D$ (95\% CI 82.3\%--86.1\%). Selecting the
top $n_{\mathrm{sel}}=64$ designs by MRF-VLM (\cref{fig:selection-loss}) incurs
a mean UVLM loss of only $\Delta_{\mathrm{sel}}=1.33$ (95\% CI $[0.92,\,2.00]$)
relative to direct UVLM selection. Over the broad design space, the quasi-steady
approximation thus preserves directional response trends and reliably guides
global distribution shift. Restricting the candidate set to higher-ranked
MRF-VLM subsets, however, flattens the response band in \cref{fig:rank-response}
and reduces rank consistency. Within the top
64 designs ($n_{\mathrm{sel}}=16$), $L/D$ rank agreement drops to 59.8\% and
mean selection loss rises to $4.88$ (95\% CI $[2.61,\,6.46]$). Within the top 20
designs ($n_{\mathrm{sel}}=5$), $L/D$ rank agreement falls to 50.0\% (random
ordering): the MRF-selected top-quartile mean UVLM $L/D$ stagnates at 26.23
versus 33.37 under direct UVLM selection, raising unrounded
$\Delta_{\mathrm{sel}}$ to $7.15$ (95\% CI $[2.76,\,10.00]$), more than five
times the full-set loss.

Comparing the force-component curves against the lift-to-drag curve (with
shaded 95\% bootstrap confidence bands) in \cref{fig:rank-agreement}
clarifies the cause of rank degradation in the high-reward region. Even when the candidate subset narrows to the top 64 and top 20 configurations,
pairwise rank agreement remains 96.9\% and 97.4\% for $C_L$, and 87.7\% and
90.5\% for $C_D$. Across the full dataset, 85.6\% of all 5,046 $L/D$ rank
inversions occur on pairs where both $C_L$ and $C_D$ individually preserve
their cross-fidelity ordering. Rank degradation in the high-reward region is
thus not caused by a failure of individual force trends, but by ratio
amplification: among tightly clustered high-performing candidates, taking the
ratio $C_L/C_D$ magnifies subtle cross-fidelity discrepancies in the relative
sensitivity of lift versus drag between quasi-steady and unsteady wake models.

\Cref{fig:fidelity-flowfield} illustrates the flow-field origin of this
inversion on a representative top-20 pair using core-plane velocity slices and
velocity-discrepancy contours (with $L/D$ computed from unrounded coefficients). Candidate A ranks first
under MRF-VLM ($L/D=49.65$, $C_L=0.864$, $C_D=0.0174$) ahead of Candidate B
($L/D=43.10$, $C_L=0.499$, $C_D=0.0116$). Under time-accurate UVLM, however,
Candidate A drops behind Candidate B ($L/D=23.94$ versus $35.01$), even though
both $C_L$ ($0.766>0.481$) and $C_D$ ($0.0320>0.0137$) maintain their individual
orderings. In the propeller/rotor--wing core plane ($y=\SI{1.25}{\metre}$ for
Candidate A and $y=\SI{1.50}{\metre}$ for Candidate B), MRF-VLM predicts a
coherent high-speed slipstream downstream of Candidate A's wing. Time-accurate
UVLM instead resolves unsteady wake distortion and a strong momentum deficit
($\Delta(V/V_\infty)$ down to $-0.18$) beneath the high-RPM aft lift rotor,
increasing $C_D$ by 84\% ($\Delta C_D=+0.0146$). In Candidate B, milder disk
loading produces mainly zero-mean blade-phase ripples across the slipstream
boundary, limiting the unsteady drag rise to 18\% ($\Delta C_D=+0.0021$). This
254-configuration paired dataset spans the milder propeller-loading domain of
$\mathcal{D}_0$ ($J_{\mathrm{prop}}\in[1.0,\,1.5]$, $r_{\mathrm{LF}}\le 49.65$),
where top-ranked designs rely on high lift ($C_L=0.864$) that triggers aft-rotor
wake distortion. At the fixed cruise design point ($J_{\mathrm{prop}}=0.93$,
$\alpha=\SI{2}{\degree}$), online learning instead exploits tractor-propeller
slipstream drag reduction at moderate lift ($C_L\approx 0.26\text{--}0.30$,
\cref{fig:uvlm-histories}), allowing cross-fidelity alignment to persist to
higher $r_{\mathrm{LF}}$ values before reaching the same ratio-amplification
limit.

These findings suggest a general diagnostic principle for multifidelity design
optimization. First, strong global rank correlation does not ensure reliable
discrimination in high-performing regions, especially for ratio objectives such
as $L/D$. Second, low-fidelity solvers play distinct roles across search stages:
high global rank agreement suffices to drive broad distribution shift,
whereas local rank degradation toward random chance and rising selection loss
mark the boundary where higher-fidelity evaluations should be invoked.

\subsection{Applicability and limitations}
\label{sec:limitations}

The physical scope of the conclusions is limited by the potential-flow
approximation shared by MRF-VLM and UVLM. Both methods are suitable for
configuration comparison in attached flow, but they do not resolve viscous
separation, transition or aeroelastic deformation. UVLM explicitly resolves
rotor motion and unsteady wake evolution and serves as the reference evaluation
of higher temporal fidelity in this study. For detailed design stages involving
strong viscous effects or flow separation, selected configurations can be
further evaluated with viscous CFD simulations or wind-tunnel testing in future
work.

In online distribution learning, advantage-weighted updates without an explicit
drift penalty concentrate probability mass toward high-performing geometric
subspaces, causing a fraction of intermediate candidates to fail
geometric-interference or wake-relaxation checks. Bounded-AWR
prevents updates from collapsing onto isolated reward outliers, while the local
rank-consistency diagnostics in \cref{sec:results-ranking} provide a direct
criterion for adaptive fidelity switching in future online loops.

Finally, the representation preserves the component topology of the reference
airframe and does not include structural mass, aeroacoustics, stability,
control or manufacturing constraints in the reward. The method addresses
continuous improvement of a fixed-topology configuration rather than discovery
of a new propulsion architecture. Incorporating multidisciplinary constraints
into the same online-learning objective is a principal direction for extension.
\section{Conclusions}
\label{sec:conclusion}

This work presented a generative aerodynamic design framework for
three-dimensional eVTOL airframes over a 72-dimensional
design space. Pretraining a per-variable self-attention Transformer flow
model on 31,259 validated configurations represents cross-component geometric
couplings without memorizing training designs. Combinatorial offline ablations
show that static filtering, reweighting and conditioning outside the pretraining
sampling range yield only modest performance gains while degrading distribution
coverage. An unconditional prior is therefore used to model feasible airframe
geometry before online cruise optimization.

In the online stage, treating a complete airframe as a single-step action
evaluated by MRF-VLM allows critic-free Bounded-AWR updates to preserve
deterministic ODE sampling and standard flow-matching regression without
surrogate models. Under an equal 1,200-evaluation MRF-VLM budget, Bounded-AWR
raises the mean held-out time-accurate UVLM lift-to-drag ratio from 22.76 under
the pretrained prior to 65.25 (paired mean gain $+42.00$, 100.0\% valid-solution rate),
outperforming five representative online flow-matching baselines while retaining
geometric diversity across secondary variables. Single-round replay ablations
confirm that upper-quantile filtering sets the primary update direction, whereas
bounded exponential weighting exploits advantage gaps without single-sample
collapse. Despite substantial low-fidelity overprediction in late rounds, an
approximately 65-fold cheaper quasi-steady solver reliably drives verified
unsteady aerodynamic gains.

Cross-fidelity analysis across 254 paired configurations explains both this
global cross-fidelity transfer and its local breakdown. Globally, MRF-VLM and
UVLM achieve 84.3\% pairwise rank agreement in $L/D$ with a top-quartile
selection loss of only 1.33, confirming reliable directional guidance across the
broad design space. Within the top 20 MRF-VLM candidates, however, $L/D$ rank
agreement drops to 50.0\% and selection loss rises to 7.15, even though
individual $C_L$ and $C_D$ rank agreements remain above 90\%. Force
decomposition shows that 85.6\% of all $L/D$ rank inversions arise from ratio
amplification in $C_L/C_D$ rather than reversed component trends, establishing
local rank agreement paired with selection loss as a practical criterion for
fidelity switching.

Future work will integrate this local rank-consistency criterion into adaptive
multifidelity online learning coupled with viscous CFD verification.
Incorporating longitudinal trim, flight stability, structural mass and
aeroacoustic constraints, together with variable-topology propulsion
parameterizations, represents a natural direction for multidisciplinary
extension.
\FloatBarrier

\section*{CRediT authorship contribution statement}
\textbf{Xike Zhang:} Conceptualization, Methodology, Software, Validation,
Formal analysis, Investigation, Data curation, Visualization, Writing --
original draft. \textbf{Yi Chen:} Methodology, Investigation, Resources,
Validation, Writing -- review \& editing. \textbf{Menghua Duan:} Resources,
Validation, Project administration, Writing -- review \& editing.
\textbf{Lei Chen:} Investigation, Validation, Writing -- review \& editing.
\textbf{Kecheng Xu:} Data curation, Validation, Visualization, Writing --
review \& editing. \textbf{Hao Li:} Conceptualization, Methodology, Resources,
Supervision, Project administration, Funding acquisition, Writing -- review \&
editing. \textbf{Jun Yang:} Conceptualization, Resources, Supervision, Project
administration, Writing -- review \& editing.

\section*{Declaration of competing interest}
The authors declare that they have no known competing financial interests or
personal relationships that could have appeared to influence the work reported
in this paper.

\section*{Data availability}
Data will be made available on request.

\section*{Acknowledgments}
H.L. thanks for the supporting from the National Natural Science Foundation of China (NSFC) through grants W2541002,12602352, Guangdong Basic and Applied Basic Research Foundation through grants 2026A1515011092, the Youth Science and Technology Talent Cultivation Program of Guangdong Provincial Association for Science and Technology through grants (SKXRC2026404) and the Open Foundation of China Meteorological Administration Key Laboratory for Aviation Meteorology through grants HKQXZ-2025003. The authors appreciate the funding from Longhua District Science, Technology and Innovation Bureau, Industrial Internet and Intelligent Manufacturing Research Institute Project.

\onecolumn
\raggedbottom
\appendix
\crefalias{section}{appendix}
\counterwithin*{table}{section}
\counterwithin*{figure}{section}
\section{Complete 72-dimensional design space and pretraining sampling range}
\label{app:design-space}

\Cref{tab:a1-variables} summarizes the definitions, OpenVSP~\cite{mcdonald2022openvsp}
baseline values and initial Latin-hypercube sampling (LHS) bounds of all $d=72$
continuous geometric design variables shown in \cref{fig:design-parameterization}.
During initial LHS dataset generation, fuselage cross-section variables
(Nos.\ 51--62) are additionally subject to four scalar feasibility inequalities:
$h_{\mathrm{f},2}-h_{\mathrm{f},3}\ge\SI{0.50}{\metre}$,
$h_{\mathrm{f},3}/h_{\mathrm{f},2}\ge 0.17$,
$h_{\mathrm{f},3}/h_{\mathrm{f},2}\le 0.35$ and
$w_{\mathrm{f},2}h_{\mathrm{f},2}\ge\SI{0.55}{\metre\squared}$.

{\manuscripttablestyle
\setlength{\LTleft}{0pt}
\setlength{\LTright}{0pt}
\setlength{\LTcapwidth}{\textwidth}
\renewcommand{\arraystretch}{1.08}
\begin{longtable}{@{\extracolsep{\fill}}rlllcrr@{}}
\caption{Definitions, reference baseline values and initial LHS bounds of the
72 continuous geometric design variables.}\label{tab:a1-variables}\\
\toprule
No. & Component & Symbol & Parameter description & Unit & Reference & Initial LHS bounds \\
\midrule
\endfirsthead
\multicolumn{7}{@{}l}{Table~\thetable\ (continued)}\\[2pt]
\toprule
No. & Component & Symbol & Parameter description & Unit & Reference & Initial LHS bounds \\
\midrule
\endhead
\midrule
\multicolumn{7}{r@{}}{\footnotesize (continued on next page)}\\
\endfoot
\bottomrule
\multicolumn{7}{@{}p{\textwidth}@{}}{\vspace{1pt}\fontsize{8}{10}\selectfont $^{\dagger}$Retained OpenVSP \texttt{MS\_WING} root-container (\texttt{XSec~0}) segment attribute; active lofted lifting surfaces are governed by \texttt{XSec~1}--\texttt{2} on the main wing and \texttt{XSec~1} on the horizontal tail, while \texttt{XSec~0} airfoil parameters define the centerline root section.}\\
\endlastfoot
1  & Main wing (27) & $b_{\mathrm{w},0}$ & Root-container (\texttt{XSec~0}) semi-span$^{\dagger}$ & m & $1.00$ & $[0.75,\,1.25]$ \\
2  &  & $b_{\mathrm{w},1}$ & Active inboard/main wing panel semi-span & m & $2.4606$ & $[1.8455,\,3.0758]$ \\
3  &  & $b_{\mathrm{w},2}$ & Active winglet/tip panel semi-span & m & $0.30$ & $[0.225,\,0.375]$ \\
4  &  & $c_{\mathrm{w},0}$ & Root-container (\texttt{XSec~0}) chord$^{\dagger}$ & m & $1.00$ & $[0.70,\,1.30]$ \\
5  &  & $c_{\mathrm{w},1}$ & Active centerline root chord (\texttt{XSec~1} root) & m & $0.8202$ & $[0.55,\,1.00]$ \\
6  &  & $c_{\mathrm{w},2}$ & Main-wing outer-kink chord (\texttt{XSec~1} tip) & m & $0.70$ & $[0.45,\,0.85]$ \\
7  &  & $c_{\mathrm{w},3}$ & Main-wing tip chord (\texttt{XSec~2} tip) & m & $0.10$ & $[0.06,\,0.20]$ \\
8  &  & $\Lambda_{\mathrm{w},0}$ & Root-container (\texttt{XSec~0}) sweep$^{\dagger}$ & deg & $0.00$ & $[-5.00,\,15.00]$ \\
9  &  & $\Lambda_{\mathrm{w},1}$ & Active inboard/main wing leading-edge sweep & deg & $2.7143$ & $[-5.00,\,20.00]$ \\
10 &  & $\Lambda_{\mathrm{w},2}$ & Winglet/tip-panel leading-edge sweep & deg & $40.00$ & $[20.00,\,50.00]$ \\
11 &  & $\Gamma_{\mathrm{w},0}$ & Root-container (\texttt{XSec~0}) dihedral$^{\dagger}$ & deg & $0.00$ & $[-5.00,\,8.00]$ \\
12 &  & $\Gamma_{\mathrm{w},1}$ & Active inboard/main wing dihedral angle & deg & $0.00$ & $[-5.00,\,8.00]$ \\
13 &  & $\Gamma_{\mathrm{w},2}$ & Winglet/tip-panel dihedral angle & deg & $40.00$ & $[25.00,\,50.00]$ \\
14 &  & $\theta_{\mathrm{w},0}$ & Centerline root-section geometric twist & deg & $0.00$ & $[-5.00,\,5.00]$ \\
15 &  & $\theta_{\mathrm{w},1}$ & Outer-kink section geometric twist & deg & $0.00$ & $[-5.00,\,5.00]$ \\
16 &  & $\theta_{\mathrm{w},2}$ & Tip-section geometric twist & deg & $0.00$ & $[-5.00,\,5.00]$ \\
17 &  & $f_{\mathrm{w},0}/c$ & Centerline root-section maximum camber ratio & -- & $0.02$ & $[0.00,\,0.06]$ \\
18 &  & $f_{\mathrm{w},1}/c$ & Outer-kink section maximum camber ratio & -- & $0.02$ & $[0.00,\,0.06]$ \\
19 &  & $f_{\mathrm{w},2}/c$ & Tip-section maximum camber ratio & -- & $0.02$ & $[0.00,\,0.06]$ \\
20 &  & $x_{f,\mathrm{w},0}/c$ & Centerline root maximum-camber location & -- & $0.40$ & $[0.25,\,0.60]$ \\
21 &  & $x_{f,\mathrm{w},1}/c$ & Outer-kink maximum-camber location & -- & $0.40$ & $[0.25,\,0.60]$ \\
22 &  & $x_{f,\mathrm{w},2}/c$ & Tip-section maximum-camber location & -- & $0.40$ & $[0.25,\,0.60]$ \\
23 &  & $(t/c)_{\mathrm{w},0}$ & Centerline root thickness-to-chord ratio & -- & $0.15$ & $[0.08,\,0.20]$ \\
24 &  & $(t/c)_{\mathrm{w},1}$ & Outer-kink thickness-to-chord ratio & -- & $0.15$ & $[0.08,\,0.20]$ \\
25 &  & $(t/c)_{\mathrm{w},2}$ & Tip-section thickness-to-chord ratio & -- & $0.15$ & $[0.08,\,0.20]$ \\
26 &  & $x_{\mathrm{w}}$ & Main-wing longitudinal reference position & m & $0.00$ & $[-0.30,\,0.30]$ \\
27 &  & $z_{\mathrm{w}}$ & Main-wing vertical reference position & m & $0.00$ & $[-0.20,\,0.10]$ \\
\midrule
28 & Horizontal tail (17) & $b_{\mathrm{ht},0}$ & Root-container (\texttt{XSec~0}) semi-span$^{\dagger}$ & m & $1.00$ & $[0.75,\,1.25]$ \\
29 &  & $b_{\mathrm{ht},1}$ & Active horizontal-tail panel semi-span & m & $0.60$ & $[0.45,\,0.75]$ \\
30 &  & $c_{\mathrm{ht},0}$ & Root-container (\texttt{XSec~0}) chord$^{\dagger}$ & m & $1.00$ & $[0.70,\,1.20]$ \\
31 &  & $c_{\mathrm{ht},1}$ & Active horizontal-tail root chord (\texttt{XSec~1} root) & m & $0.40$ & $[0.25,\,0.60]$ \\
32 &  & $c_{\mathrm{ht},2}$ & Horizontal-tail tip chord (\texttt{XSec~1} tip) & m & $0.30$ & $[0.18,\,0.45]$ \\
33 &  & $\Lambda_{\mathrm{ht},0}$ & Root-container (\texttt{XSec~0}) sweep$^{\dagger}$ & deg & $0.00$ & $[-10.00,\,20.00]$ \\
34 &  & $\Lambda_{\mathrm{ht},1}$ & Active horizontal-tail leading-edge sweep & deg & $0.00$ & $[-10.00,\,20.00]$ \\
35 &  & $\Gamma_{\mathrm{ht},0}$ & Root-container (\texttt{XSec~0}) dihedral$^{\dagger}$ & deg & $0.00$ & $[-5.00,\,10.00]$ \\
36 &  & $\Gamma_{\mathrm{ht},1}$ & Active horizontal-tail dihedral angle & deg & $0.00$ & $[-5.00,\,10.00]$ \\
37 &  & $\theta_{\mathrm{ht},0}$ & Horizontal-tail root-section geometric twist & deg & $0.00$ & $[-5.00,\,5.00]$ \\
38 &  & $\theta_{\mathrm{ht},1}$ & Horizontal-tail tip-section geometric twist & deg & $0.00$ & $[-5.00,\,5.00]$ \\
39 &  & $f_{\mathrm{ht},0}/c$ & Horizontal-tail root maximum camber ratio & -- & $0.02$ & $[0.00,\,0.05]$ \\
40 &  & $f_{\mathrm{ht},1}/c$ & Horizontal-tail tip maximum camber ratio & -- & $0.00$ & $[0.00,\,0.05]$ \\
41 &  & $(t/c)_{\mathrm{ht},0}$ & Horizontal-tail root thickness-to-chord ratio & -- & $0.15$ & $[0.08,\,0.18]$ \\
42 &  & $(t/c)_{\mathrm{ht},1}$ & Horizontal-tail tip thickness-to-chord ratio & -- & $0.10$ & $[0.08,\,0.18]$ \\
43 &  & $x_{\mathrm{ht}}$ & Horizontal-tail longitudinal position & m & $2.70$ & $[2.20,\,3.20]$ \\
44 &  & $z_{\mathrm{ht}}$ & Horizontal-tail vertical position & m & $-0.10$ & $[-0.30,\,0.08]$ \\\pagebreak
45 & Vertical tail (6) & $s_{\mathrm{v},b}$ & Vertical-tail span scaling factor & -- & $1.00$ & $[0.70,\,1.30]$ \\
46 &  & $s_{\mathrm{v},c}$ & Vertical-tail chord scaling factor & -- & $1.00$ & $[0.70,\,1.30]$ \\
47 &  & $\Lambda_{\mathrm{v}}$ & Vertical-tail leading-edge sweep angle & deg & $25.00$ & $[10.00,\,35.00]$ \\
48 &  & $(t/c)_{\mathrm{v}}$ & Vertical-tail thickness-to-chord ratio & -- & $0.15$ & $[0.08,\,0.18]$ \\
49 &  & $x_{\mathrm{v}}$ & Vertical-tail longitudinal position & m & $2.50$ & $[2.20,\,3.00]$ \\
50 &  & $z_{\mathrm{v}}$ & Vertical-tail vertical position & m & $-0.10$ & $[-0.20,\,0.30]$ \\
\midrule
51 & Fuselage (12) & $d_{\mathrm{f},0}$ & Fuselage nose circular diameter & m & $0.15$ & $[0.08,\,0.25]$ \\
52 &  & $w_{\mathrm{f},1}$ & Forward fuselage section width & m & $0.75$ & $[0.55,\,0.95]$ \\
53 &  & $h_{\mathrm{f},1}$ & Forward fuselage section height & m & $0.8578$ & $[0.60,\,1.10]$ \\
54 &  & $w_{\mathrm{f},2}$ & Mid-fuselage section width & m & $0.75$ & $[0.55,\,0.95]$ \\
55 &  & $h_{\mathrm{f},2}$ & Mid-fuselage section height & m & $0.8578$ & $[0.78,\,1.10]$ \\
56 &  & $w_{\mathrm{f},3}$ & Aft-fuselage transition width & m & $0.5712$ & $[0.35,\,0.75]$ \\
57 &  & $h_{\mathrm{f},3}$ & Aft-fuselage transition height & m & $0.20$ & $[0.16,\,0.28]$ \\
58 &  & $w_{\mathrm{f},4}$ & Rear tailcone section width & m & $0.5712$ & $[0.35,\,0.75]$ \\
59 &  & $h_{\mathrm{f},4}$ & Rear tailcone section height & m & $0.20$ & $[0.16,\,0.28]$ \\
60 &  & $d_{\mathrm{f},5}$ & Fuselage tail-tip circular diameter & m & $0.10$ & $[0.05,\,0.18]$ \\
61 &  & $x_{\mathrm{f}}$ & Fuselage longitudinal reference position & m & $-0.9016$ & $[-1.20,\,-0.60]$ \\
62 &  & $z_{\mathrm{f}}$ & Fuselage vertical reference position & m & $-0.635$ & $[-0.85,\,-0.45]$ \\
\midrule
63 & Tractor propellers (5) & $D_p$ & Tractor-propeller disk diameter & m & $1.00$ & $[0.70,\,1.30]$ \\
64 &  & $\beta_{3/4,p}$ & Tractor-propeller blade pitch at $0.75R$ & deg & $20.00$ & $[10.00,\,35.00]$ \\
65 &  & $x_p$ & Tractor-propeller longitudinal position & m & $-0.57$ & $[-0.90,\,-0.30]$ \\
66 &  & $y_p$ & Tractor-propeller lateral semi-span & m & $1.311$ & $[0.90,\,1.70]$ \\
67 &  & $z_p$ & Tractor-propeller vertical position & m & $-0.10$ & $[-0.35,\,0.20]$ \\
\midrule
68 & Lift rotors (5) & $D_l$ & Lift-rotor disk diameter & m & $1.00$ & $[0.70,\,1.30]$ \\
69 &  & $\beta_{3/4,l}$ & Lift-rotor blade pitch at $0.75R$ & deg & $20.00$ & $[10.00,\,35.00]$ \\
70 &  & $x_l$ & Lift-rotor longitudinal position & m & $1.75$ & $[1.20,\,2.30]$ \\
71 &  & $y_l$ & Lift-rotor lateral semi-span & m & $1.311$ & $[0.90,\,1.70]$ \\
72 &  & $z_l$ & Lift-rotor vertical position & m & $0.25$ & $[0.00,\,0.60]$ \\
\end{longtable}}

\clearpage
\section{Surface discretization and MRF-VLM numerical sensitivity}
\label{app:mrf-sensitivity}

\Cref{tab:b1-mrf} summarizes the component mesh breakdown of the reference
configuration (3,422 thin vortex-lattice elements and 1,398 thick fuselage
panels across 19 parts) and MRF-VLM discretization sensitivity at the cruise
design point (\cref{tab:solver-settings}). Relative to the finest tested
settings, the baseline setup ($4{,}820$ elements, $N_{\mathrm{w}}=24$,
$N_{\mathrm{r}}=25$) differs in averaged airframe $L/D$ by $2.13\%$
under $1.74\times$ surface refinement, $2.40\%$ at $N_{\mathrm{w}}=32$ and
$0.11\%$ at $N_{\mathrm{r}}=35$. Across the 254 paired multi-point
configurations, single-azimuth and three-azimuth-averaged MRF-VLM analyses
achieve $91.69\%$ pairwise rank agreement.

\begin{table}[H]
  \centering
  \caption{Reference component mesh breakdown and MRF-VLM discretization
  sensitivity at the cruise design point.}
  \label{tab:b1-mrf}
  \begin{tabularx}{\textwidth}{@{}Y l r c c c r@{}}
    \toprule
    Study / Component & Discretization setting & Elements & $N_{\mathrm{w}}$ & $N_{\mathrm{r}}$ & $\overline{C}_L^{\mathrm{LF}} / \overline{C}_D^{\mathrm{LF}}$ & $L/D$ ($\Delta\%$) \\
    \midrule
    \multicolumn{7}{@{}l}{Component breakdown, baseline reference mesh of 19 parts} \\
    Main wing, bilateral & Thin vortex lattice & 744 & --- & --- & --- & --- \\
    Horizontal tail, bilateral & Thin vortex lattice & 272 & --- & --- & --- & --- \\
    Vertical tail, bilateral & Thin vortex lattice & 390 & --- & --- & --- & --- \\
    Fuselage & Thick surface panels & 1,398 & --- & --- & --- & --- \\
    Tractor propellers, $2\times 3$ blades & Thin vortex lattice & 1,008 & --- & --- & --- & --- \\
    Lift rotors, $2\times 3$ blades & Thin vortex lattice & 1,008 & --- & --- & --- & --- \\
    \midrule
    \multicolumn{7}{@{}l}{Surface mesh refinement at $N_{\mathrm{w}}=24$, $N_{\mathrm{r}}=25$} \\
    Coarse mesh & $0.72\times$ chord/span density & 2,730 & 24 & 25 & $0.2600 / 0.01017$ & $25.57$ ($+9.13\%$) \\
    Baseline mesh$^\star$ & $1.00\times$ default resolution & 4,820 & 24 & 25 & $0.2450 / 0.01024$ & $23.93$ ($+2.13\%$) \\
    Fine mesh & $1.32\times$ chord/span density & 8,368 & 24 & 25 & $0.2544 / 0.01086$ & $23.43$ (ref.) \\
    \midrule
    \multicolumn{7}{@{}l}{Spatial wake discretization on baseline mesh at $N_{\mathrm{r}}=25$} \\
    Coarse wake & $N_{\mathrm{w}}=16$ & 4,820 & 16 & 25 & $0.2607 / 0.01053$ & $24.75$ ($+5.94\%$) \\
    Baseline wake$^\star$ & $N_{\mathrm{w}}=24$ & 4,820 & 24 & 25 & $0.2450 / 0.01024$ & $23.93$ ($+2.40\%$) \\
    Extended wake & $N_{\mathrm{w}}=32$ & 4,820 & 32 & 25 & $0.2625 / 0.01124$ & $23.37$ (ref.) \\
    \midrule
    \multicolumn{7}{@{}l}{Wake-relaxation iterations on baseline mesh at $N_{\mathrm{w}}=24$} \\
    Short relaxation & $N_{\mathrm{r}}=15$, iter.\ 11--15 mean & 4,820 & 24 & 15 & $0.2449 / 0.01021$ & $23.98$ ($+0.11\%$) \\
    Baseline relaxation$^\star$ & $N_{\mathrm{r}}=25$, iter.\ 21--25 mean & 4,820 & 24 & 25 & $0.2450 / 0.01024$ & $23.93$ ($-0.11\%$) \\
    Extended relaxation & $N_{\mathrm{r}}=35$, iter.\ 31--35 mean & 4,820 & 24 & 35 & $0.2452 / 0.01023$ & $23.95$ (ref.) \\
    \bottomrule
  \end{tabularx}
  \tablenote{$^\star$Default MRF-VLM settings adopted throughout pretraining dataset generation and online learning. Lift-to-drag ratios and relative differences $\Delta\%$ are evaluated from full-precision force coefficients prior to rounding.}
\end{table}

\section{Time-accurate UVLM multi-revolution convergence}
\label{app:uvlm-convergence}

\Cref{tab:c1-uvlm} summarizes the multi-revolution convergence of time-accurate
free-wake UVLM across the 16 independent Bounded-AWR cruise configurations (22
azimuthal steps per propeller revolution over $N_{\mathrm{rev}}=4$ revolutions)
and the 254 paired multi-point configurations. Between Revolution 3 and the
fourth-revolution averaging window $W_{\mathrm{HF}}$, ensemble-mean cruise
$\overline{C}_L^{\mathrm{HF}}$ changes by $0.43\%$ (prior to four-decimal
rounding) and $\overline{C}_D^{\mathrm{HF}}$ changes by $0.00016$ ($1.6$ drag
counts). On the 254-configuration paired dataset, Revolutions 3 and 4 exhibit a
median relative $L/D$ difference of $0.80\%$ and $98.57\%$ pairwise rank
agreement (31,670 of 32,131 pairs).

\begin{table}[H]
  \centering
  \caption{Revolution-by-revolution convergence of window-averaged UVLM
  aerodynamic coefficients.}
  \label{tab:c1-uvlm}
  \setlength{\tabcolsep}{0pt}
  \begin{tabular*}{\textwidth}{@{\extracolsep{\fill}}l l c c c r@{}}
    \toprule
    Evaluation set & Averaging window & $\overline{C}_L^{\mathrm{HF}}$ & $\overline{C}_D^{\mathrm{HF}}$ & Mean $L/D$ & Convergence vs.\ Rev.\ 4 \\
    \midrule
    Bounded-AWR cruise, $N_{\mathrm{eval}}=16$ & Rev.\ 2, $t/T_{\mathrm{rev}}\in[1,\,2]$ & $0.2708$ & $0.00473$ & $57.87$ & Slipstream transit \\
     & Rev.\ 3, $t/T_{\mathrm{rev}}\in[2,\,3]$ & $0.2745$ & $0.00405$ & $68.31$ & Median $|\Delta| = 4.64\%$ \\
     & Rev.\ 4, $t/T_{\mathrm{rev}}\in[3,\,4]^\star$ & $0.2734$ & $0.00421$ & $65.25$ & Reference window $W_{\mathrm{HF}}$ \\
    \midrule
    Paired dataset, $|\mathcal{C}|=254$ & Rev.\ 3 vs.\ Rev.\ 4 ($W_{\mathrm{HF}}$) & --- & --- & --- & $|\Delta|_{\mathrm{med}}=0.80\%$, $\rho_{\mathrm{rank}}=98.57\%$ \\
    \bottomrule
  \end{tabular*}
  \tablenote{$^\star$Final-revolution averaging window $W_{\mathrm{HF}}$ adopted in the manuscript; $\overline{C}_L^{\mathrm{HF}}$, $\overline{C}_D^{\mathrm{HF}}$ and Mean $L/D$ report ensemble averages of sample-level window-averaged force coefficients and sample lift-to-drag ratios across $N_{\mathrm{eval}}=16$ configurations.}
\end{table}
\FloatBarrier

\twocolumn
\flushbottom

\bibliographystyle{elsarticle-num}
\bibliography{references}

\end{document}